\documentclass[a4paper,twocolumn,titlepage]{quantumarticle}
\pdfoutput=1
\usepackage[T1]{fontenc}
\usepackage[colorlinks,hyperindex,breaklinks]{hyperref}

\begin{document}
%\author{cxt130330 }

\title{A Hybrid QAOA-Rodeo Algorithm Framework for Solving Combinatorial Optimization Problems}

\author{Christopher~I.~Timms}
\email{timms137@nmsu.edu}
\affiliation{Department of Computer Science \\
New Mexico State University \\
Las Cruces, NM, USA}

\begin{abstract}
    This article proposes a hybrid quantum algorithm that combines Multi-Angle QAOA (MA-QAOA) with the Rodeo Algorithm (RA) to yield high fidelity solutions to combinatorial optimization problems in the presence of simulated noise. MA-QAOA serves to steer the initial wave function towards the solution state and the Rodeo Algorithm then amplifies this state exponentially. The hybrid approach allows for reduced exposure of the MA-QAOA algorithm to noise by limiting the number of layers required and for the Rodeo Algorithm to work efficiently by filtering a wave function with an already strengthened fidelity with the target state. The precise eigenvalues, which are required for the Rodeo Algorithm to amplify the target state consistently, can be determined by a proposed extension of the Rodeo Algorithm that uses additional control qubits as well as interference to exponentially suppress fluctuations in the cost function that hide the signal. This extended version enables an exponential increase in eigenvalue precision given a linear increase in quantum resources when cost Hamiltonians are examined due to the ease with which modular angles can be computed from very large ones. Both versions of the Rodeo Algorithm can be employed together to minimize the number of shots needed to acquire information about eigenvalues and also correct for readout errors that corrupt the solution being searched for on a qubit by qubit basis. If the problem's cost Hamiltonian involves relatively few eigenvalues, such as for the Max-Cut problem involving unweighted, 3-Regular graphs, the eigenvalue tomography techniques can be bypassed altogether by simply observing the behavior of the traditional Rodeo Algorithm for each of the relevant eigenvalues. The outcomes imply the possibility of solving combinatorial optimization problems with substantially elevated logical error rates compared with competing approaches.
\end{abstract}

\maketitle

\section{Introduction}

One of the defining features of problems in computational physics, quantum chemistry, nuclear structure, and condensed matter physics concerns the ability to discern the eigenvalues and eigenvectors of a Hamiltonian~\cite{Gu2026,Abrams1999,Georgescu2014,Parker2020}. While this information is crucial for conducting quantum simulations, the Hilbert spaces of the Hamiltonians that define these systems grow exponentially with the number of qubits, which makes analysis of the eigenspectrum impractical~\cite{Nielsen2000,Caves2003}. This exponential growth of the Hilbert space is closely related to the structure of combinatorial optimization problems, which are NP-Hard problems that include the Max-Cut, graph coloring, traveling salesman, and portfolio optimization problems~\cite{Cheng2024,Hadfield2023,Guerreschi2019,Huot2024,Farhi2014}. These problems can be mapped onto a cost Hamiltonian whose ground state encodes the solution. The ability to efficiently resolve the spectral features of these Hamiltonians is one of the central challenges for near-term quantum computation~\cite{Stechly2023,Kremenetski2023}.

The Quantum Approximate Optimization Algorithm (QAOA), introduced by Farhi et al., is one of the most promising candidates to solve this challenge~\cite{Farhi2014}. QAOA encodes the relevant combinatorial optimization problem within a cost Hamiltonian $\hat{\mathrm{H}}_\mathrm{C}$ and attempts to find the ground state solution of this Hamiltonian through the use of both quantum and classical processing. QAOA generates a solution state by applying multiple layers of a cost unitary, $e^{-i\gamma_p \hat{\mathrm{H}}_\mathrm{C}}$, followed by a mixing unitary, $e^{-i\beta_p \hat{\mathrm{H}}_\mathrm{M}}$. The angles $\gamma_p$ and $\beta_p$ are optimized for each of the layers, such that the expectation value $\langle\hat{\mathrm{H}}_\mathrm{C}\rangle$ is minimized~\cite{Blekos2024}. 

In the limit that the number of layers $p$ goes to infinity, QAOA is theoretically guaranteed to arrive at the ground state, which encodes the solution to the combinatorial optimization problem~\cite{Farhi2014}. Even when the number of layers is finite, the solution will have a non-trivial overlap with the ground state~\cite{Wurtz2022,Kremenetski2023}. Figure~\ref{fig:QAOAExplanation} describes in greater detail how the QAOA algorithm operates and how it is configured to solve a particular version of the Max-Cut problem. Despite the fact that QAOA has proven to be robust to noise, it is still restricted by its depth requirements, which increases the exposure of the algorithm to noise, as well as the hardness of the classical optimization landscape~\cite{Yanakiev2024,Blekos2024}.

The Rodeo Algorithm (RA), introduced by Choi, Lee, Bonitati, Qian, and Watkins, uses a measurement driven process to prepare an eigenstate by iteratively filtering out unwanted components of the output state~\cite{Choi2021}. Each iteration applies a controlled unitary, defined by the unitary $e^{-i(\hat{\mathrm{H}}) t}$, to an ancilla/control qubit initialized in the $|-\rangle$ state, along with several target qubits, followed by a phase rotation on the ancilla qubit that transforms the unitary to $e^{-i(\hat{\mathrm{H}}-\epsilon) t}$ and finally involves a measurement of this ancilla in the X-direction. Upon measurement, eigenstates that do not have an eigenenergy close to $\epsilon$ are filtered out and the eigenstate whose eigenenergy is close to $\epsilon$ is amplified. Therefore, unwanted components of the output state are exponentially suppressed and the target eigenstates are amplified by a factor that depends on how close $\epsilon$ is to the target eigenenergy~\cite{Choi2021,Rocha2024,Cohen2023,Patkowski2026}. The basics of this algorithm are described in greater detail in Figure~\ref{fig:RodeoAlgorithm}. In addition, the behavior of this algorithm has been demonstrated on IBM quantum devices~\cite{Qian2024}.

While the RA has an exceptional ability to efficiently determine the eigenenergies and eigenstates of smaller Hamiltonians, it requires a large enough overlap between the initial state and the target state to be effective~\cite{Qian2024,Choi2021,Cohen2023}. This prohibits the algorithm from determining the eigenspectrum of arbitrarily large Hamiltonians as well as its use for enhancing the solution states of cost Hamiltonians that encode combinatorial optimization problems of reasonable size. In this work, we apply the RA to amplify the solution provided by a version of QAOA to substantially high fidelities and demonstrate the resilience of this method to various forms of noise in the absence of any other types of error correction or mitigation. This allows for a significant reduction in the number of layers required by QAOA, the ability to arrive at effective solutions with reasonable quantum hardware, and necessitates the addition of only a few ancilla qubits. 

The amplification requires exact knowledge of the eigenenergy of the solution whose determination relies upon an extended setup of the RA that allows for an exponential increase in precision for determining the exact eigenvalues of a Hamiltonian given a linear increase in required quantum resources, while having very little (or absolutely no) knowledge of the eigenstates associated with these eigenenergies~\cite{Choi2021}. This allows QAOA and the RA to be two complementary approaches that help combat the weaknesses of the other. QAOA adiabatically steers the wave function towards the solution state, but becomes increasingly susceptible to noise as the number of layers increases; whereas the RA exponentially increases the fidelity between the output wave function and the target state, but requires a substantial amount of shot counts if the wave function is not initialized properly. 

{\bf Contributions:} The main contributions of this paper, which are further defined in Section IV, are:
\begin{itemize}
    \item The development and numerical demonstration of an extended version of the RA that uses additional ancilla qubits to reduce the fluctuations in the cost function so that the eigenspectrum of Hamiltonians of any arbitrary size can be analyzed.
    \item The use of both the traditional and extended versions of the RA to enhance the eigenstate solutions of Multi-Angle QAOA (MA-QAOA) used to solve combinatorial optimization problems, which involves the inclusion of simulated noise.
    \item The use of both versions of the RA to iterate through qubits and determine if a readout error has occurred on individual qubits.
\end{itemize}

The remainder of this work is organized as follows: Section II discusses previous work related to these findings. Section III provides an overview of QAOA and the RA. Section IV introduces the extensions made to the RA as well as the QAOA-RA hybrid design and defines how these frameworks are tested. Section V presents numerical results from simulations of these proposed setups. Finally, Section VI discusses the implications and avenues for future work and Section VII provides a conclusion.

\section{Related Works}

Advancements in the RA is an active area of research that has been used to exponentially amplify various eigenstates and efficiently determine eigenvalues for Hamiltonians of limited size~\cite{Choi2021,Qian2024}. Most of the Hamiltonians analyzed are those that pertain to nuclear physics, condensed matter physics, chemistry, as well as Hamiltonians that model interacting spins~\cite{Wang2024,Bazavov2025,FortesInfanteGomes2024,Qian2024,Choi2021}. Due to the fact that the RA has traditionally been used to acquire the spectral information of physical Hamiltonians, this algorithm has been designed to limit the total time evolution required by the composite unitaries to maximize the algorithm's benefits~\cite{Rocha2026,Cohen2023,Bazavov2025}. Moreover, the RA requires a sufficiently large overlap between the initial wave function and the target eigenstate to work effectively~\cite{Qian2024,Choi2021,Cohen2023}.

Various works have applied methods similar to this work including adding dimensions to the ancilla qubit for the purpose of reducing the effects of noise and even using adiabatic strategies such as QAOA to precondition the RA to optimize performance. However, these studies rely on methods that reduce the total runtime of the algorithm so that physical Hamiltonians can be characterized~\cite{Rocha2026,Bazavov2025}. In contrast, the cost unitary used by QAOA can incorporate a term corresponding to time that can be any arbitrarily high value, while having almost negligible impact on the actual runtime of the algorithm. This is a result of the fact that rotations involving the cost Hamiltonian can be decomposed into a series of Z-rotations and entanglement operations and the analog to time translates into the sizes of the angles used for the Z-rotations~\cite{Hadfield2019,Farhi2014}. Since arbitrarily high values for these angles can be efficiently translated into smaller angles using modular arithmetic, methods such as increasing the number of dimensions that compose the ancilla qubits or pre-conditioning the RA with QAOA can be exploited in ways that do not experience these limitations with respect to the runtime of the algorithm when characterizing the eigenspectrum of the cost Hamiltonian~\cite{Brent2011}.

\section{Overview}
\label{Overview}

\begin{figure*}
\centering
	\includegraphics[width=0.9\textwidth]{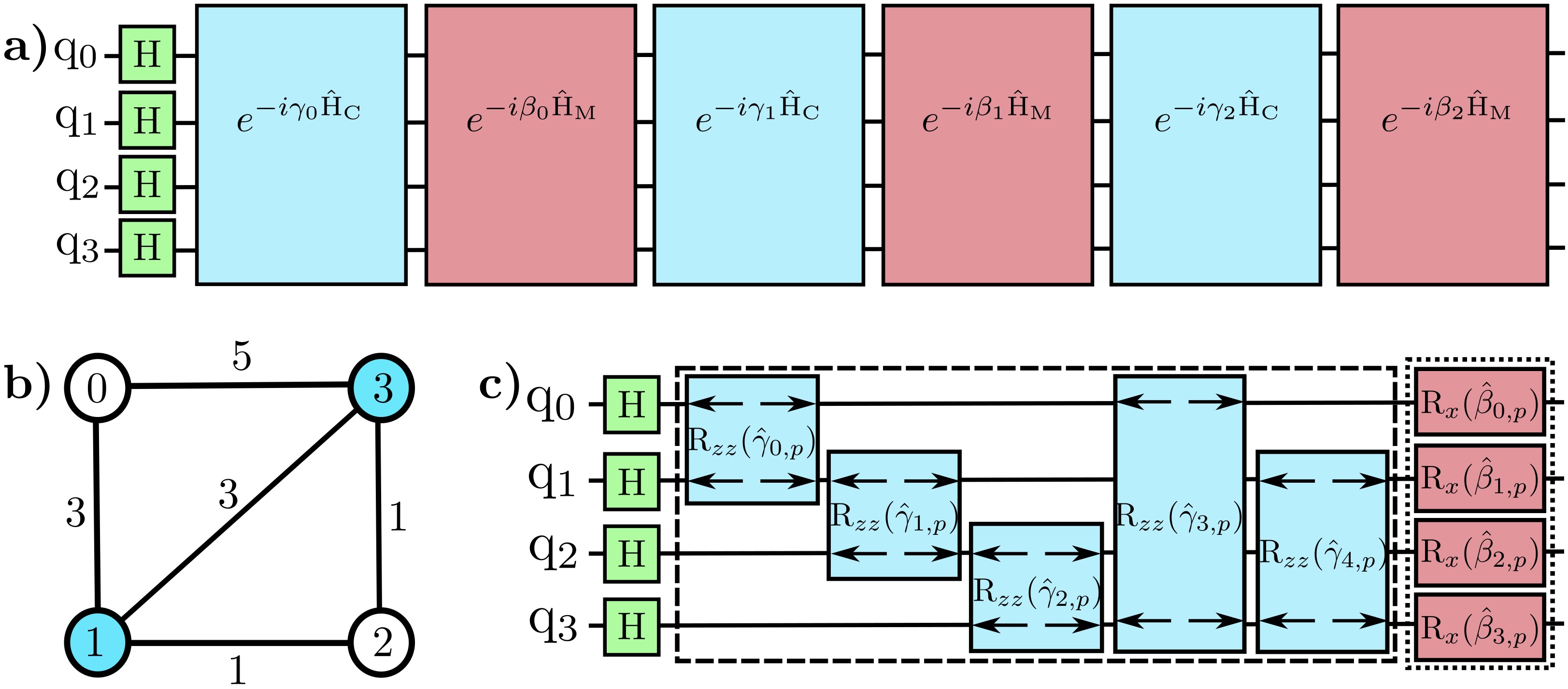}
    \caption{Illustrations of how the QAOA and MA-QAOA algorithms are used to solve the Max-Cut problem. a) describes how to construct the QAOA algorithm where the system is first initialized in an equal superposition of all possible solutions using the Hadamard gates depicted with the green boxes. Subsequently, alternating sequences of the cost unitary (blue) followed by the mixing unitary (red) are applied over several layers. b) portrays a graph whose solution according to the Max-Cut problem is to cut the edges that connect the nodes given in blue and those given in white. c) elucidates how to solve the problem in b) with MA-QAOA where the system is initialized in an equal superposition of all possible solutions with Hadamard gates, the cost unitary is seen with the blue boxes, and the mixing unitary is seen with the red boxes. The ZZ-rotations each act between the topmost qubit that the blue boxes cover and the bottommost qubit and none of the qubits in between and are also labeled by the arrows. c) depicts the implementation of only one layer of MA-QAOA, but multiple layers can be added.}
    \label{fig:QAOAExplanation}
\end{figure*}

\subsection{QAOA}

The Quantum Approximate Optimization Algorithm is a hybrid quantum-classical approach that promises to solve combinatorial optimization problems very effectively with noisy quantum hardware; making the algorithm a prime candidate to achieve quantum advantage~\cite{Farhi2014,Chen2024,Farhi2016}. QAOA bases its design on the adiabatic evolution of a system evolving to its ground state and functions by first initializing the system in a superposition of all possible states/solutions through applying Hadamard gates on all of the relevant qubits and then repeatedly applying alternating sequences of a cost unitary followed by a mixing unitary. The cost unitary is applied by rotating a cost Hamiltonian ($\hat{\mathrm{H}}_\mathrm{C}$), which encodes the combinatorial optimization problem to be solved, by an angle $\gamma_p$ and the mixing unitary is applied by rotating a mixing Hamiltonian by an angle $\beta_p$ where the index $p$ defines the layer. 

The mixing unitary is generally implemented as a series of X-rotations on all of the relevant qubits using an angle of $2\times \beta_p$~\cite{Blekos2024,Farhi2014}. An example that helps illustrate how to set up the QAOA algorithm is given by Figure~\ref{fig:QAOAExplanation} a), where the green boxes represent the application of the Hadamard gates, the blue boxes represent each application of the cost unitary, and the red boxes represent each application of the mixing unitary. The angles $\gamma_p$ and $\beta_p$ are optimized for each layer $p$ of this alternating sequence, so that the algorithm reaches the ground state as quickly as possible, and as the number of layers approaches infinity, the algorithm is guaranteed to reach the ground state~\cite{Farhi2014,Medvidovic2021}.

\subsection{Multi-Angle QAOA}

Multi-Angle QAOA (MA-QAOA) is an extended version of QAOA which rotates each instance of the cost unitary and the mixing unitary with multiple angles as opposed to one angle. The use of multiple angles allows for the variational algorithm to arrive at better solutions with fewer layers, but comes at the cost of an increasingly complex optimization landscape. The angles $\gamma_{l_c,p}$ and $\beta_{l_m,p}$ are used to rotate each of the terms in the cost and mixing unitaries, respectively, where $p$ defines the layer and $l_c$ and $l_m$ defines the index of the term. For the mixing unitary, each term can correspond to each of the X-rotations involved and MA-QAOA is executed by optimizing each of the angles for these X-rotations ($\beta_{l_m,p}$); whereas standard QAOA sets each of these angles to be the same for each layer $p$~\cite{Herrman2022,Gaidai2024}. 

In QAOA, the cost Hamiltonian is always in the form of an Ising Hamiltonian, which allows for the cost unitary to be applied using only ZZ-rotations between pairs of qubits and Z-rotations on individual qubits~\cite{Lotshaw2022,Rajabi2026,LaRose2022}. A Z-rotation $\mathrm{R}_z (\gamma_{l_c,p})$ performs a rotation with the Pauli-Z matrix and applies a phase of $e^{-i\gamma_{l_c,p}/2}$ to the $|\uparrow\rangle$ state and a phase of $e^{i\gamma_{l_c,p}/2}$ to the $|\downarrow\rangle$ state. A ZZ-rotation $\mathrm{R}_{zz}(\gamma_{l_c,p})$ performs a rotation using the $Z\otimes Z$ matrix, which is the tensor product of the Pauli-Z matrix with itself, and applies a phase of $e^{-i\gamma_{l_c,p}/2}$ to the $|\downarrow \downarrow\rangle$ and $|\uparrow\uparrow \rangle$ states and a phase of $e^{i\gamma_{l_c,p}/2}$ to the $|\uparrow\downarrow\rangle$ and $|\downarrow\uparrow\rangle$ states. As with the terms associated with the mixing unitary, MA-QAOA optimizes each of the angles $\gamma_{l_c,p}$ associated with the cost unitary whereas standard QAOA sets all of these angles to be the same for each layer $p$~\cite{Herrman2022,Gaidai2024}.

\subsection{The Max-Cut Problem}

One of the main combinatorial optimization problems used for benchmarking the QAOA algorithm is the Max-Cut problem. The problem statement for the Max-Cut problem is that for a given graph $G=(V,E,W)$ with a certain number of vertices/nodes $|V|$ and edges $|E|$ that connect the nodes, divide the nodes into two groups, such that the sum of the weights $|W|$ of the edges between the two groups is maximized. The attractive feature of the Max-Cut problem is that while the optimization version of the problem (finding the maximum cut size as well as the actual cuts) is NP-Hard, the decision version (finding the maximum cut size) is NP-Complete, which means that it can be reduced in polynomial time to a wide variety of other NP-Complete problems whose efficient solutions can have significant societal impact~\cite{Goemans1995,Karp1972,Farhi2014,Garey2002}.

The analysis with MA-QAOA solves the Max-Cut problem for weighted as well as unweighted, 3-Regular graphs. The cost Hamiltonian for this version of the Max-Cut problem is given by
\begin{equation}
\hat{\mathrm{H}}_\mathrm{C}=\sum_{(i,j)\in E}\frac{w_{i,j}}{2} (Z_i Z_j - I).
\label{CostHamiltonian}
\end{equation}
where $i$ and $j$ are the nodes that are connected by each of the edges in the set $E$, $w_{i,j}$ are the weights for each of the edges, $I$ is the identity matrix, and $Z$ is the Pauli-Z matrix~\cite{Sureshbabu2024,Blekos2024,Magann2022}. Figure~\ref{fig:QAOAExplanation} depicts how to transform the graph that encodes the Max-Cut problem in b) into the circuit in c). The nodes of the graph being analyzed in b) are represented by the circles that are labeled with numbers. The lines between the nodes convey the edges and the numbers next to the lines define the weights of each of the edges. This signifies that the vertices that compose the graph are $V=\{0,1,2,3\}$, the edges are $E=\{(0,1),(1,2),(2,3),(0,3),(1,3)\}$, and the associated weights are $W=\{3,1,1,5,3\}$. The solution to this particular problem has the nodes 1 and 3 (blue) in one group and the nodes 0 and 2 (white) in the other group. 

Figure~\ref{fig:QAOAExplanation} c) illustrates the layout of the corresponding circuit that finds the solution to this version of the Max-Cut problem with MA-QAOA. As with Figure~\ref{fig:QAOAExplanation} a), the green boxes in Figure~\ref{fig:QAOAExplanation} c) represent the Hadamard gates that place the system in an equal superposition of all possible solutions. The blue boxes surrounded by the dashed lines in Figure~\ref{fig:QAOAExplanation} c) describe how to construct one instance of the cost unitary for the graph given in Figure~\ref{fig:QAOAExplanation} b) with each of the individual qubits corresponding to each of the nodes of the graph. Each edge of the graph necessitates the application of a ZZ-rotation between the qubits that represent the vertices connected by each of these edges. If we iterate through each of the edges, the first edge $(0,1)$ with weight 3 results in a ZZ-rotation between qubits $q_0$ and $q_1$ by an angle of $\hat{\gamma}_{0,p}=3\times 2\times \gamma_{0,p}$, the second edge $(1,2)$ with a weight of 1 results in a ZZ-rotation between qubits $q_1$ and $q_2$ by an angle of $\hat{\gamma}_{1,p}=1\times 2\times\gamma_{1,p}$, the third edge $(2,3)$ with weight 1 results in a ZZ-rotation between qubits $q_2$ and $q_3$ by an angle of $\hat{\gamma}_{2,p}=1\times 2\times \gamma_{2,p}$, and so forth. The mixer in Figure~\ref{fig:QAOAExplanation} c) is seen by the boxes in red surrounded by the dotted lines and involves X-rotations by an angle of $2\times \beta_{l_m,p}=\hat{\beta}_{l_m,p}$. The mixing Hamiltonian is given as
\begin{equation}
\hat{\mathrm{H}}_\mathrm{M}=\sum_{i} X_i.
\end{equation}
where $i$ sums over all of the nodes/qubits of the graph and $X$ defines the Pauli-X matrix~\cite{Hadfield2019,Herrman2022,Gaidai2024}.

\subsection{The Rodeo Algorithm}
\label{RodeoAlgorithm}

\begin{figure*}
\centering
	\includegraphics[width=0.9\textwidth]{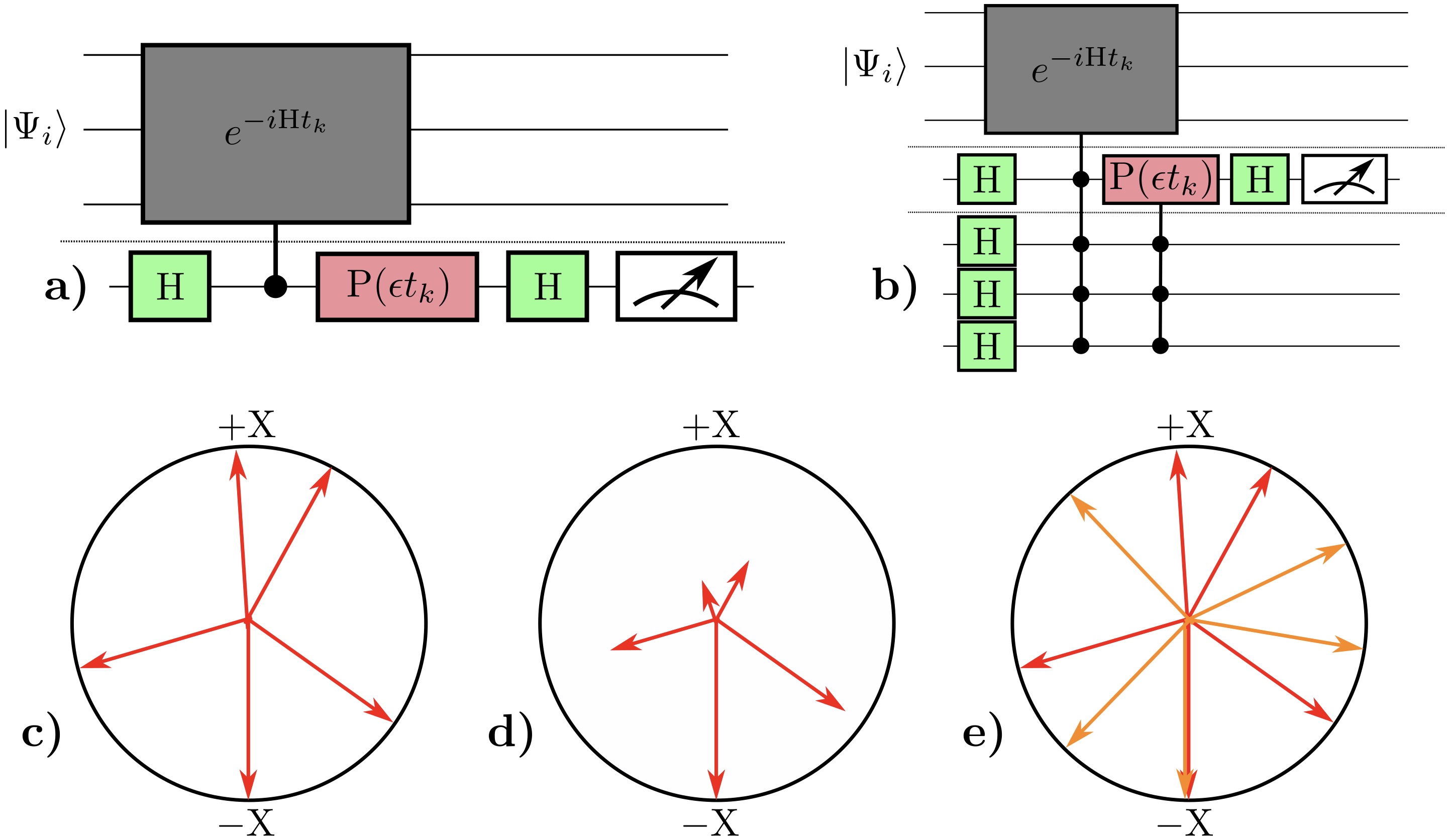}
    \caption{a) represents the traditional implementation of the RA where if the measurement at the end results in the qubit returning to the spin down state that it started out in, then the eigenstate corresponding to the energy $\epsilon$ is amplified in the first register. b) represents the extended setup that uses strong biases of the qubit in the second register towards the spin down state to determine if $\epsilon$ corresponds to an eigenvalue of the Hamiltonian of interest $\mathrm{H}$. c), d), and e) illustrate how the mixed states that define the qubit in the second register are composed of various constituent states in the X-Y plane. c) and d) depict how the mixed state is set up for the traditional implementation of the RA a) immediately before and after the measurement, respectively. e) characterizes the mixed state of the extended setup b) immediately before the measurement has been made. Even though the measurements that occur at the end of a) and b) are actually in the Z-direction, the Hadamard operations that occur before these measurements causes them to effectively take place in the X-direction, which is why the arrows in c), d), and e) are portrayed as pointing in the X-Y plane.}
    \label{fig:RodeoAlgorithm}
\end{figure*}

Figure~\ref{fig:RodeoAlgorithm} a) is an illustration that explains the measurement-driven process that amplifies the state corresponding to the energy $\epsilon$. The qubits in the first register are initialized in the state $|\Psi_i\rangle$ and the qubit in the second register is initialized in the spin down state and subsequently has a Hadamard gate act upon it such that it now exists in a superposition of spin up and spin down. This is followed by the actions of a controlled unitary that acts on all of the qubits. If the qubit in the second register is spin up, a unitary acts upon the qubits in the first register. A phase gate then applies a phase to the spin up component of the qubit in the second register, which is then followed by a Hadamard gate and a measurement~\cite{Qian2024,Choi2021,Cohen2023,Rocha2024}.

Figure~\ref{fig:RodeoAlgorithm} c) depicts how the actions of the circuit in Figure~\ref{fig:RodeoAlgorithm} a) affect the possible outcomes for the qubit in the second register (before the measurement is made) where a mixed state is generated. If the $\epsilon$ used for the phase gate is carefully tuned to an eigenvalue of $\mathrm{H}$, then the constituent state of the overall mixed state corresponding to this eigenvalue will simply have a global phase applied to it and this constituent state will end up pointing in the same spin down direction that it started out in ($-\mathrm{X}$ in the diagram). The other constituent states of the mixed state generated will point in seemingly random orientations about the X-Y plane. 

Figure~\ref{fig:RodeoAlgorithm} d) illustrates the same mixed state in c) after a measurement has been performed on the qubit in the second register and the outcome is spin down. For this outcome, the constituent states in Figure~\ref{fig:RodeoAlgorithm} c) that were closest to pointing directly spin down will make the largest contributions towards this new mixed state in Figure~\ref{fig:RodeoAlgorithm} d) and as the constituent states in Figure~\ref{fig:RodeoAlgorithm} c) move towards being spin up, they will move towards making smaller contributions to the mixed state depicted in Figure~\ref{fig:RodeoAlgorithm} d). Once the measurement is performed, the magnitude of the constituent states in Figure~\ref{fig:RodeoAlgorithm} d) will have a direct correlation with the magnitude of their corresponding eigenstates that compose the final output state of the qubits in the first register. Therefore, upon successful measurement of the qubit in the second register in the spin down state, the eigenstate with the eigenvalue of interest and corresponding to the constituent state oriented in the spin down ($-\mathrm{X}$) direction in Figure~\ref{fig:RodeoAlgorithm} d) will have its magnitude amplified within the qubits in the first register, whereas the other eigenstates will either be reduced in magnitude or not amplified to the same extent as the target eigenstate~\cite{Qian2024,Choi2021,Cohen2023,Rocha2024}.

The degree to which a state or several states are amplified is given by the fidelity or overlap. If $|\Psi\rangle$ describes a wave function and $\rho_{tar}$ describes a target state represented as a density matrix, then the fidelity between this wave function and the target state is given by
\begin{equation}
\mathrm{FD} = \langle \Psi | \rho_{tar} |\Psi\rangle.
\end{equation}
And if there are multiple target states, then the overall fidelity is obtained by simply adding all of the fidelities for the relevant target states~\cite{Nielsen2000}.

\section{The Extended Rodeo Algorithm and QAOA}
\label{ExtendedRAAndQAOA}

The overall assessment comes in two parts. The first focuses on quantifying how well the extended RA discerns the locations of eigenvalues of a Hamiltonian in energy space and how well the traditional version of the RA refines particular eigenstates when exact eigenvalues are inputted. Second, both of these methods are tested to discover how well they are able to enhance the correct solutions given by MA-QAOA in the presence of noise without the use of any other types of error correction or mitigation.

\subsection{The Extended Rodeo Algorithm}
\label{RAExtended}

In order to apply the RA to QAOA, it is essential to determine the exact eigenenergy of the ground state with very little error. However, as Hamiltonian sizes become larger, it becomes exponentially more difficult to obtain the necessary overlap between the initial wave function and the target state for the traditional RA to be successful. Moreover, larger Hamiltonians result in contributions from all of the components of the eigenspectrum overpowering the contributions from the eigenstate of interest with respect to observable effects on the spin up versus down bias of the ancilla qubit~\cite{Qian2024,Choi2021,Cohen2023,Rocha2024}.

Figure~\ref{fig:RodeoAlgorithm} b) presents a method to generate a bias for the qubit in the second register to be pointed in the spin down state if $\epsilon$ is set to be an eigenvalue of the Hamiltonian $\mathrm{H}$, while also being robust to the noise generated by the other components of the eigenspectrum of $\mathrm{H}$. The additional third register allows for multiple timings $t_k$ to be applied at once for both the controlled unitary as well as the phase gate. The timing used depends on the orientation of the qubits within this third register, which means that the number of independent timings $t_k$ scales according to $2^{n_c}$ where $n_c$ is the number of qubits in the third register. The outcomes associated with these multiple timings can then interfere with one another to decrease the effects of noise and increase the effects of the target state on the measurement performed at the end of the circuit. 

Figure~\ref{fig:RodeoAlgorithm} e) illustrates how the circuit in b) applies this interference to generate a robust target signal from the eigenstate of interest, while having the contributions from the other components of the eigenspectrum destructively interfere with one another. The red and the orange arrows represent two different sets of timings $t_k$. The states corresponding to the eigenvalue of interest are reoriented by the controlled-phase gate, after the controlled unitary has applied phases, to pointing directly spin down in the X-direction for both the timings represented by the red and orange arrows when the value for $\epsilon$ is set equal to an eigenvalue of the Hamiltonian. The states corresponding to the other eigenvalues are oriented in seemingly random positions about the X-Y plane due to the large timings used. The constructive interference due to the contributions from the eigenstate of interest represented by the red and orange arrows pointed directly spin down in the X-direction causes there to be an observable bias for the qubit in the second register; whereas the contributions of all the other states destructively interfere with one another to generate a bias that tends toward zero. When $\epsilon$ is not set equal to an eigenvalue of the Hamiltonian, then each of the states will point in seemingly random positions about the Bloch sphere due to the large timings used and no net bias will be generated.

Several techniques test the efficacy of the tomographic methods used for ascertaining the eigenvalues of the Hamiltonian of interest both in the presence of various forms of noise and in the absence of noise. Figure~\ref{fig:RodeoNoise}, which illustrates how noise is applied to both the various versions of the RA and the execution of MA-QAOA, helps to visually describe how these tests were performed. Within a), the boxes in green labeled by the letter S represent operations that initialize the qubits. Many times these initialization processes can involve simply applying Hadamard gates to each of the relevant qubits, which are also represented by green boxes (but are labeled by the letter H), to place them in an equal superposition of all possible states. The application of noise is depicted with the white boxes (labeled $\mathrm{N}_1$, $\mathrm{N}_2$, $\mathrm{N}_3$, $\mathrm{N}_{3,b}$), the controlled unitary that time evolves the Hamiltonian of interest is depicted with the control operations attached to the gray boxes, and the controlled phase gate is depicted as the control operations attached to the red boxes. 

Within the configuration of the RA that is subject to noise, the controlled unitaries and the controlled phase gate are split into two parts that each involve half the time evolution of the original configuration so that noise can be modeled to interrupt these operations. When all of the noise is set to zero, the circuit represented in Figure~\ref{fig:RodeoNoise} a) reduces to those found in Figures~\ref{fig:RodeoAlgorithm} a) and b). When only the operations involved with the qubits in the first and second register of Figure~\ref{fig:RodeoNoise} a) are included (reducing the controlled phase gates to phase gates and using only one control for the controlled unitary), then the circuit reduces to Figure~\ref{fig:RodeoAlgorithm} a); but when all of the operations of the entire circuit are involved, then the circuit becomes the one shown in Figure~\ref{fig:RodeoAlgorithm} b). We can refer to setups involved with the first case as enhancement strategies (ES) and those involved with the second case as tomographic strategies (TS).

The first series of techniques that test the enhancement strategies (ES) and tomographic strategies (TS) will be the only evaluation that sets the noise corresponding to $\mathrm{N}_{3,b}=0$ to be different from $\mathrm{N}_3$ and all other evaluations will set $\mathrm{N}_{3,b}=\mathrm{N}_3$. The methods for testing the tomographic strategies are listed as:
\begin{itemize}
    \item[TS 1.] Setting the initialization procedures (green boxes labeled S) to be Hadamard operations applied to all of the relevant qubits and setting the noise for $\mathrm{N}_1$, $\mathrm{N}_2$, and $\mathrm{N}_3$ to be zero.
    \item[TS 2.] Having the initialization procedures set up the relevant qubits to be in a completely thermalized state (a density matrix composed of only diagonal entries with equal value), set $\mathrm{N}_1=\mathrm{N}_2=0$, and have the boxes labeled $\mathrm{N}_3$ correspond to:
    \begin{itemize}
        \item[a.] No noise ($\mathrm{N}_3=0$)
        \item[b.] A maximal amount of bit flip noise
        \item[c.] A maximal amount of phase flip noise
    \end{itemize}
\end{itemize}
Meanwhile, the single method for testing the enhancement strategy within this set is:
\begin{itemize}
    \item[ES 1.] Having the initialization operations set up the relevant qubits to be in a completely thermalized state (a density matrix composed of only diagonal entries with equal value), setting the noise to be $\mathrm{N}_1=\mathrm{N}_2=\mathrm{N}_3=0$, and repeating the operations within the dashed box in Figure~\ref{fig:RodeoNoise} a) for a certain number of iterations.
\end{itemize}
For cases in this text not involving these experiments (including TS 3. below), the concept of enhancement strategies can be referred to by ESRA and that of tomographic strategies can be referred to by TSRA.

The Hamiltonians used for the TS assessments are diagonal Hamiltonians whose diagonal elements are drawn between $\delta_i\in [0,0.001]$ and the Hamiltonians for the ES assessments are random Hermitian Hamiltonians that are created using the equation $\mathrm{H}_{\mathrm{herm}}=Q \Lambda Q^{-1}$ where $Q$ is a matrix whose columns are randomly generated orthonormal vectors and $\Lambda$ is a matrix of eigenvalues whose diagonal entries are random numbers drawn between $\delta_i\in [0,0.001]$. The noise channels are applied with Kraus operators where for bit flip noise, $\mathrm{K}_0 = \sqrt{1-p_B} I$ and $\mathrm{K}_1=\sqrt{p_B} \sigma_X$, while for phase flip noise, the Kraus operators are $\mathrm{K}_0=\sqrt{1-p_{PH}} I$ and $\mathrm{K}_1 = \sqrt{p_{PH}} \sigma_Z$. Here, $I$ is a single qubit identity matrix, $\sigma_X$ is the Pauli-X matrix, $\sigma_Z$ is the Pauli-Z matrix, $p_B$ is the probability associated with bit flips, and $p_{PH}$ is the probability associated with phase flips~\cite{Nielsen2000,Watrous2018,Wilde2013}. The implementation of maximal amounts of bit flip noise and phase flip noise is given by the probabilities $p_B=p_{PH}=0.5$. Moreover, when a set of qubits are initialized in a completely thermal state, this is modeled by simply applying bit flip errors with probability $p_B=0.5$ to each of the relevant qubits.

Finally, the timings ($t_k$) for the analyses above are determined by the equation $t_k=2^{u_k}/70$ where $u_k$ is obtained by first drawing a random number $r$ uniformly and continuously between $r \in [0,5]$ and then using the equation
\begin{equation}
u_k= (36 + \mathrm{mod} (r+\frac{k}{2^{n_c}},5)).
\label{TimingEquation}
\end{equation}
where $n_c$ is the number of qubits in the third register and the $\mathrm{mod}$ function defines the use of modular arithmetic.

One additional test will be added to the tomographic strategies above, where:
\begin{itemize}
    \item[TS 3.] The size of the energy window being swept over as well as the individual energy steps that data is obtained for is reduced by a factor of 10 and the equation for $u_k$ is changed to $u_k= (36+\mathrm{log}_2 (10) + \mathrm{mod} (r+\frac{k}{2^{n_c}},5))$.
\end{itemize}
This will be used to demonstrate the ability to obtain exponentially more precise measurements of the eigenenergies with a linear increase in quantum resources by utilizing the increase in frequencies associated with fluctuations in the cost function resulting from the increased values of $t_k$. All investigations of the extended version of the RA use a cost function that is formulated as
\begin{equation}
\label{costfunction}
C = 0.5 - \frac{\nu_{\downarrow}}{\nu_{\downarrow}+\nu_{\uparrow}}.
\end{equation}
where $C$ is the cost function, $\nu_{\downarrow}$ is the probability to observe a spin down outcome, and $\nu_{\uparrow}$ is the probability to observe a spin up outcome.

\subsection{Noise Models and MA-QAOA Setup}
\label{MAQAOASetup}

\begin{figure*}
\centering
	\includegraphics[width=0.9\textwidth]{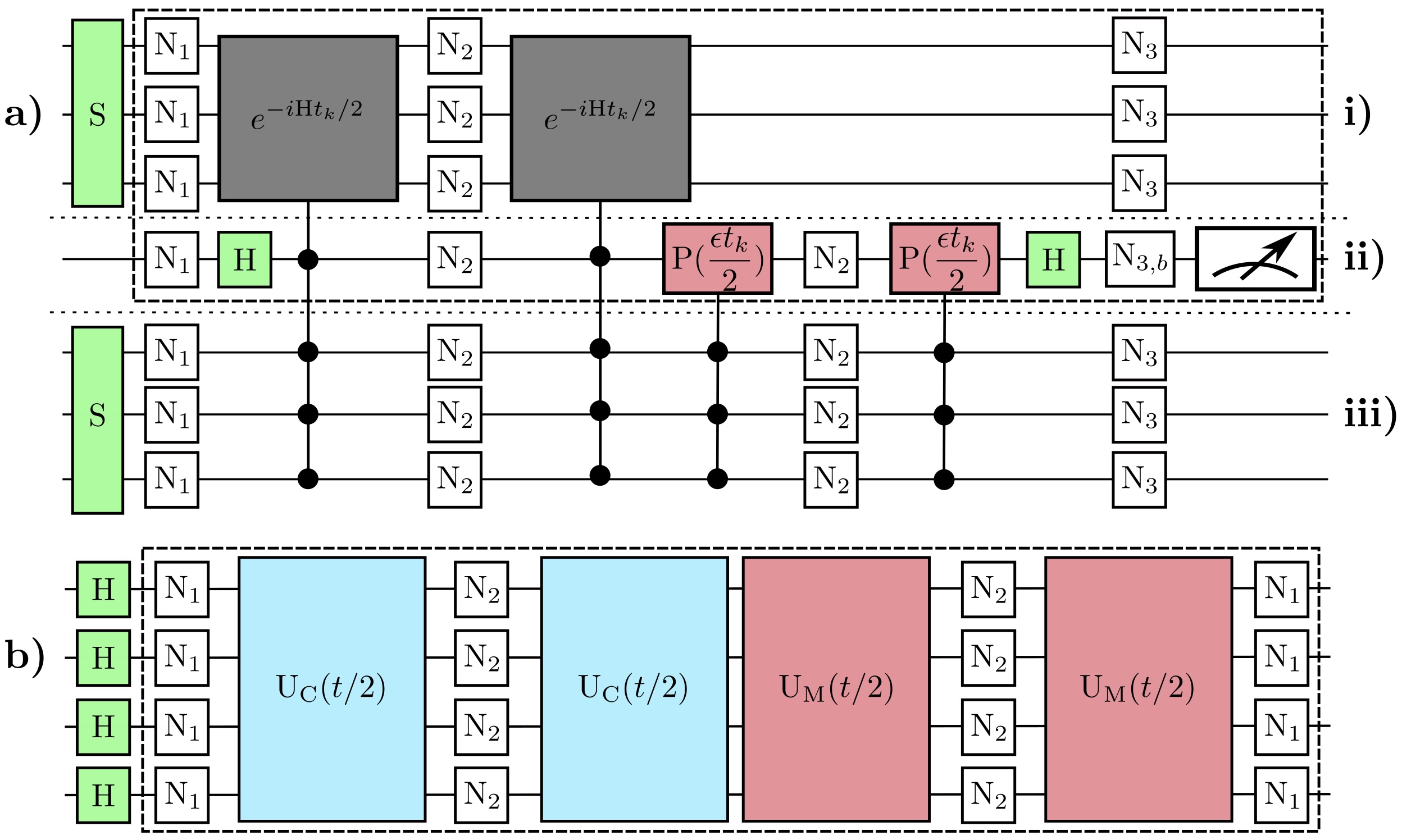}
    \caption{An explanatory diagram of how the circuits for the RA, the extended RA, and MA-QAOA are set up to accommodate for noise. a) depicts the setup for the RA and the extended RA where the first, second, and third register of qubits are labeled by i), ii), and iii), respectively. All three registers portray the layout for the noisy realization of the extended RA, whose noiseless version is given in Figure~\ref{fig:RodeoAlgorithm} b), while only the first two registers portray the layout for the noisy realization of the original RA, whose noiseless version is given in Figure~\ref{fig:RodeoAlgorithm} a). For the case corresponding to Figure~\ref{fig:RodeoAlgorithm} a) within this figure, the gates in the dashed box can be applied repeatedly to exponentially amplify the eigenvector of interest. The noise of the system is applied with the white boxes labeled $N_1$, $N_2$, $N_3$, and $N_{3,b}$, while the green boxes labeled S initialize the relevant qubits in the appropriate state. b) explains how the noisy version of MA-QAOA is applied. The Hadamard operations are represented by the green boxes labeled H, the white boxes labeled $N_1$ and $N_2$ apply noise to the system, and the region surrounded by the black box can be applied repeatedly for multiple layers of MA-QAOA.}
    \label{fig:RodeoNoise}
\end{figure*}

The strengths of the RA are well suited to enhance the strengths of QAOA. In the absence of noise, QAOA is very effective at driving an initial state to the solution state, which means relatively few shots are needed to obtain the solution. In the limit that the number of layers approaches infinity, QAOA is guaranteed to arrive at the solution ground state. However, as the number of layers increases, the algorithm becomes exposed to increasing levels of the noise that plagues real world quantum systems. Thus, after a certain threshold has been reached, increasing the number of layers becomes ineffective at searching for the ground state~\cite{Farhi2014,Medvidovic2021,Yanakiev2024,Blekos2024}.

Meanwhile, the RA requires few layers, is very robust to certain types of noise, and can be used to increase the amplitude of the solution state exponentially; thereby, surpassing the semi-adiabatic behavior of the QAOA algorithm. The drawback of the RA is the number of shots needed to discern information about the eigenstate of interest, but as the fidelity between the eigenstate of interest and the initial state $|\Psi_i\rangle$ increases, the number of shots required also decreases~\cite{Choi2021,Qian2024,Cohen2023,Rocha2024}. Therefore, this work analyzes the use of the RA to amplify the ground state of a cost Hamiltonian that encodes a combinatorial optimization problem after QAOA has worked to magnify this solution from a superposition of all possible solutions. 

This can be done by using the extended version of the RA to detect the precise eigenvalues associated with the solution obtained using QAOA so that the ground state eigenvalue can be used to exponentially amplify the ground state eigenvectors that solve the problems being studied. Alternatively, eigenvalues and eigenstates can be recognized by first having the traditional version amplify signals of interest to facilitate the actions of the extended version to make the workflow more efficient. If the use of the extended version of the RA becomes problematic in the presence of noise, the amplification can be performed by examining cost Hamiltonians that have a relatively small number of distinct eigenvalues, iterating over each of these eigenvalues, and using the RA to find the eigenstates associated with these eigenvalues after QAOA has been implemented~\cite{Bravyi2022}.

Figure~\ref{fig:RodeoNoise} b) illustrates how noise is applied to circuits that execute MA-QAOA for solving combinatorial optimization problems. The operations that execute one layer of MA-QAOA lie within the box composed of dashed lines and these operations can be repeated to execute multiple layers. The boxes in blue represent the application of the cost unitary and the boxes in red represent the application of the mixing unitary. The cost unitary and the mixing unitary are split into two parts in order to model noise interrupting these two processes during their actual administration. The two blue boxes together implement the entire cost unitary, but each individual box represents half the total evolution time of the entire unitary. Therefore, for each term in the cost unitary, the $t/2$ factor in Figure~\ref{fig:RodeoNoise} b) corresponds to a ZZ-rotation by an angle of $t/2=2\times w_{i,j}\gamma_{l_c,p}/2$ where $w_{i,j}$ is the weight for term $l_c$ and $\gamma_{l_c,p}$ is the angle for term $l_c$ and layer $p$. Similarly, for each term in the mixing unitary (each qubit of the QAOA algorithm), the $t/2$ factor corresponds to an X-rotation by an angle of $t/2=2\times \beta_{l_m,p}/2$ where $\beta_{l_m,p}$ is the angle for term $l_m$ and layer $p$.

There are three noise models used for both the application of MA-QAOA as well as the TSRA and ESRA that analyze the resulting wave function. Two of these noise models are those that define bit flip and phase flip noise and whose mathematical formulations are described in the previous sub-section. The third noise model is for single qubit depolarizing errors, whose Kraus operators are defined by $\mathrm{K}_0=(\sqrt{1-3p_D/4}) I$, $\mathrm{K}_1=(\sqrt{p_D/4}) \sigma_X$, $\mathrm{K}_2= (\sqrt{p_D/4}) \sigma_Y$, and $\mathrm{K}_3=(\sqrt{p_D/4}) \sigma_Z$. Here, $p_D$ is the probability of experiencing a depolarizing error, $\sigma_X$ is the Pauli-X matrix, $\sigma_Y$ is the Pauli-Y matrix, and $\sigma_Z$ is the Pauli-Z matrix~\cite{Nielsen2000,Watrous2018,Wilde2013}. When noise represented by the white boxes in Figure~\ref{fig:RodeoNoise} is applied, the values for $p_B$, $p_{PH}$, and $p_D$ are pre-defined for the boxes labeled $\mathrm{N}_1$, $\mathrm{N}_2$, and $\mathrm{N}_3$. For each white box, first bit flip noise is applied, then phase flip noise, and finally single qubit depolarizing noise. When the noise for $\mathrm{N}_1$, $\mathrm{N}_2$, and $\mathrm{N}_3$ are set to zero, Figure~\ref{fig:RodeoNoise} b) becomes equivalent to Figure~\ref{fig:QAOAExplanation} c) and, as stated previously, Figure~\ref{fig:RodeoNoise} a) becomes equivalent to Figures~\ref{fig:RodeoAlgorithm} a) and b).

When performing analysis on how the noise impacts the performance of the circuits associated with the RA along with MA-QAOA, three different noise levels are used; where for each noise level, the levels of bit flip, phase flip, and depolarizing errors are independently defined. For the rest of the text, these noise levels will be referred to by the prefix NL and are given as:
\begin{itemize}
    \item[NL 1.] $p_B=p_{PH}=p_{D}=0$ for $\mathrm{N}_1$, $\mathrm{N}_2$, $\mathrm{N}_3$.
    \item[NL 2.]
    \begin{itemize}
        \item[$\diamond$] $p_B=p_{PH}=0.00225$ and $p_D=0.00375$ for $\mathrm{N}_1$ and $\mathrm{N}_3$
        \item[$\diamond$] $p_B=p_{PH}=0.001125$ and $p_D=0.001875$ for $\mathrm{N}_2$
    \end{itemize}
    \item[NL 3.]
    \begin{itemize}
        \item[$\diamond$] $p_B=p_{PH}=0.0045$ and $p_D=0.0075$ for $\mathrm{N}_1$ and $\mathrm{N}_3$
        \item[$\diamond$] $p_B=p_{PH}=0.00225$ and $p_D=0.00375$ for $\mathrm{N}_2$
    \end{itemize}
\end{itemize}
As stated previously, for these simulations, $\mathrm{N}_3=\mathrm{N}_{3,b}$.

In contrast to the previous investigations described regarding the tomographic and enhancement methods involving the RA, these investigations always set the timings according to Equation~\ref{TimingEquation} and the eigenenergies associated with both the Hamiltonian used for the controlled unitary as well as the (controlled) phase gate are scaled accordingly. The cost Hamiltonian for the weighted Max-Cut problem is given by Equation~\ref{CostHamiltonian} where the graphs used are randomly generated 3-Regular graphs, which have weights randomly drawn between $w_{i,j}\in [-2,2]$ for analyses requiring exact eigenvalues to be determined using the TSRA and have weights always set to one for analyses only requiring integer valued eigenvalues.

There are two Hamiltonians used to construct the controlled unitary to simulate the RA: one for the ESRA and the other for the TSRA; both of whose formulations are initialized according to the cost Hamiltonian described in Equation~\ref{CostHamiltonian}, which is set to have a minimum value of one. The cost Hamiltonian for the ESRA is simply scaled using the original cost Hamiltonian according to $\hat{\mathrm{H}}_{\mathrm{C,1}}=\hat{\mathrm{H}}_{\mathrm{C}}/[1000\times \mathrm{max}(\hat{\mathrm{H}}_\mathrm{C})]$ where $\mathrm{max}(\hat{\mathrm{H}}_\mathrm{C})$ is the maximum entry of $\hat{\mathrm{H}}_\mathrm{C}$. The cost Hamiltonian for the TSRA defines an energy window where $\epsilon_i$ is the start of the energy window and $\epsilon_f$ is the end. These values are first scaled according to $\epsilon_i^\prime=\epsilon_i/[1000\times \mathrm{max}(\hat{\mathrm{H}}_\mathrm{C})]$ and $\epsilon_f^\prime=\epsilon_f/[1000\times \mathrm{max}(\hat{\mathrm{H}}_\mathrm{C})]$. Using this energy window along with $\hat{\mathrm{H}}_{\mathrm{C,1}}$, the cost Hamiltonian for the TSRA becomes $\hat{\mathrm{H}}_{\mathrm{C,2}}=10^{-8}\times \hat{\mathrm{H}}_{\mathrm{C,1}}/|\epsilon_f^\prime-\epsilon_i^\prime|$ and the energy window is then further scaled according to $\epsilon_i^{\prime\prime}=10^{-8}\times \epsilon_i^\prime/|\epsilon_f^\prime-\epsilon_i^\prime|$ and $\epsilon_f^{\prime\prime}=10^{-8}\times \epsilon_f^\prime/|\epsilon_f^\prime-\epsilon_i^\prime|$. There will be only one assessment in Section~\ref{IntegratingBoth} where both the TSRA and ESRA will use the Hamiltonian defined by $\hat{\mathrm{H}}_{\mathrm{C,2}}$.

All tomographic examinations involving solutions produced by MA-QAOA will involve 1,000 equidistant points along the energy window starting with $\epsilon_i^{\prime\prime}$ and ending with $\epsilon_f^{\prime\prime}$. Again, this energy rescaling is to allow for the same sets of timings to be used regardless of the energy window and can be interchanged with a modified set of timings. Discerning which energies and random timings to use will be more cumbersome in the real world than with simulation, but experimentalists have the luxury of not needing these precise ranges for the procedures to work.

In order to analyze the outputs of the MA-QAOA circuit with the TSRA and ESRA, the output wave function of Figure~\ref{fig:RodeoNoise} b) is used as input for the circuits represented in Figure~\ref{fig:RodeoNoise} a). Specifically, the green box in Figure~\ref{fig:RodeoNoise} a) labeled S for only the first register can simply be replaced by the circuit represented in Figure~\ref{fig:RodeoNoise} b). Meanwhile, for the analyses involving the TSRA for MA-QAOA, the green box labeled S within the third register will represent the application of Hadamard gates to each of the relevant qubits. As previously stated, the ESRA will not make use of the qubits or operations in the third register. For cases where the ESRA and TSRA are used together, the green box for the first register in Figure~\ref{fig:RodeoNoise} a) can initially represent the output of the circuit in Figure~\ref{fig:RodeoNoise} b) before 20 iterations of the ESRA are deployed and this output can then initialize the qubits in the first register (green box) for the TSRA given by all the gates in Figure~\ref{fig:RodeoNoise} a) where the green box in the third register, again, describes Hadamard gates applied to each of the relevant qubits.

\section{Numerical Results}

\begin{figure*}
\centering
	\includegraphics[width=0.9\textwidth]{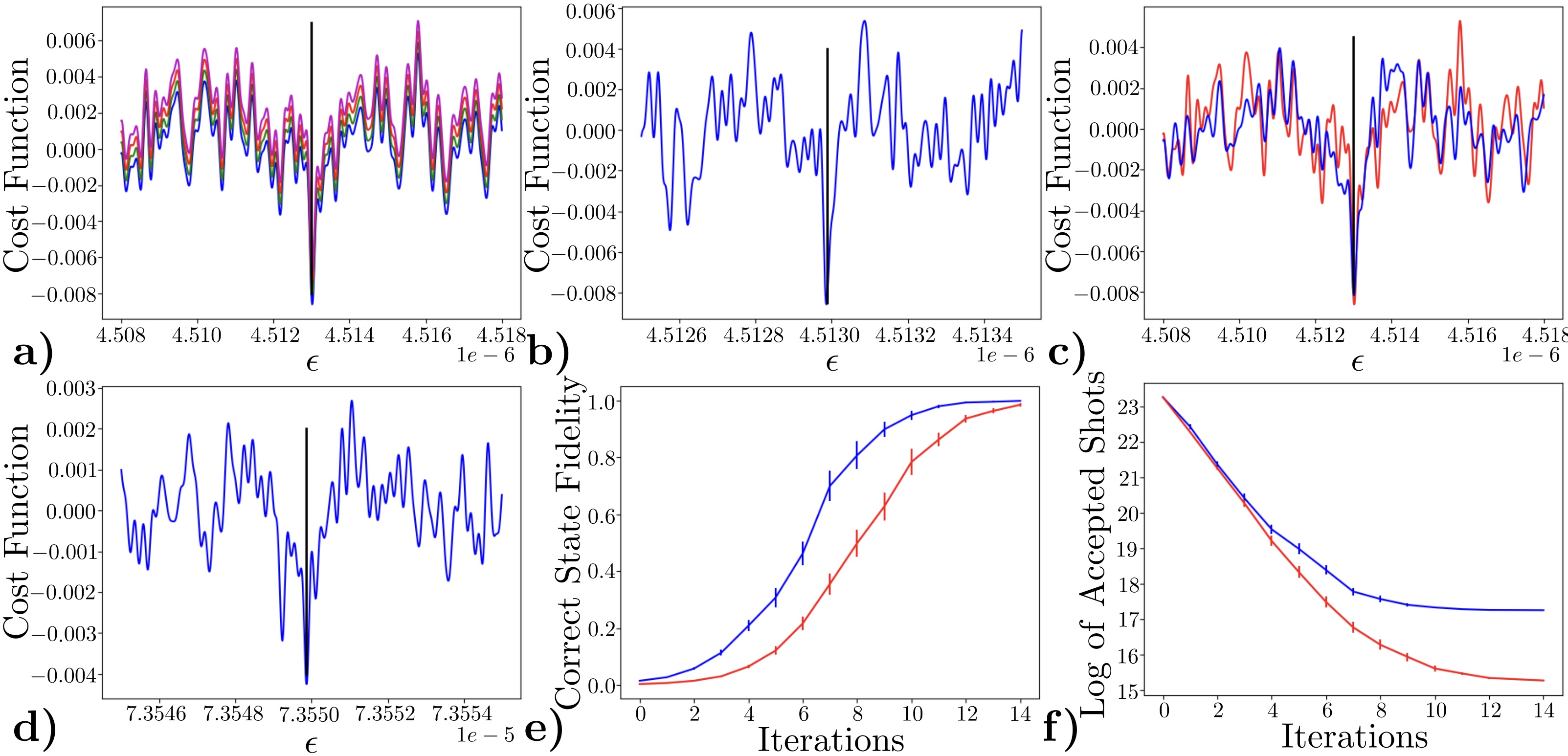}
    \caption{Results from eigensystem readings of the ground state energy of a diagonal Hamiltonian where in a)-d) the vertical black bar in each of the plots represents the position of the ground state energy along the X-axis. a) depicts comparisons between various implementations of the tomographic circuit in Figure~\ref{fig:RodeoAlgorithm} b) that obtains measurements for a Hamiltonian with 6 qubits and that uses 9 qubits in the third register for cases TS 1. (blue), TS 2. a. (green), TS 2. b. (red), and TS 2. c. (magenta). b) illustrates the exponential gains in eigenvalue precision accessed when the TS 3. method is used. c) shows how a decrease in cost function fluctuations occurs when the number of qubits in the third register is increased to 10 (blue) as opposed to 9 (red), and d) demonstrates that the circuit can be extended to analyzing 7 qubit Hamiltonians when 10 qubits are used in the third register. Both c) and d) use method TS 1. for analysis. e) and f) display results that quantify the performance of the ES 1. strategy for 6 qubits (blue) and 8 qubits (red). e) illustrates the fidelity between the output state and the target state being enhanced for each iteration, while f) illustrates how the log of the number of accepted shots scales with each iteration.}
    \label{fig:Tomography}
\end{figure*}

\subsection{Efficiently Determining Eigenvalues and Eigenvectors}

Figure~\ref{fig:Tomography} displays all of the results from the tomographic and enhancement strategies presented in Section~\ref{RAExtended}. The data for the tomographic strategies is given by Figures~\ref{fig:Tomography} a), b), c), and d) and involves 1,000 equidistant points along the energy window given by the X-axis; whereas the data for the enhancement strategies is given by Figures~\ref{fig:Tomography} e) and f). Figure~\ref{fig:Tomography} a) presents the numerical results for TS 1. (blue), TS 2. a. (green), TS 2. b. (red), and TS 2. c. (magenta) when a Hamiltonian size of 6 qubits is studied and 9 qubits are used in the third register. These four curves clearly exhibit a significant dip in the cost function that occurs at the relevant eigenenergy, which is given by the position of the black bar. The rendered data actually have the exact same values of the cost function for each of the values of $\epsilon$ that the energy window sweeps over. However, each of the responses of the cost function are slightly offset from one another (with the blue curve giving the real response) in order to demonstrate that they exactly follow each other. 

The fact that the curves corresponding to TS 1. and TS 2. a. follow each other exactly means that the same results are obtained regardless of whether the qubits in the first and third registers are initialized using Hadamard gates or as completely thermalized states. This is important because this indicates that not only is this setup robust to noise that occurs before this circuit is actually executed, but the circuits depicted in Figure~\ref{fig:RodeoNoise} a) can examine any arbitrary Hermitian Hamiltonian without having any knowledge of the eigenstates that compose this Hamiltonian. This is a consequence of the fact that a completely thermalized state represents a state that is maximally mixed with each of the possible states regardless of eigenbasis~\cite{Nielsen2000}.

The results from TS 2. b. and TS 2. c. verify that the circuits are completely immune to any amounts of bit flip noise and phase flip noise, respectively, applied to the qubits in the first and third registers after the circuits have been completed. This immunity to any kind of noise implies that if a unitary that composes the algorithm is decomposed into individual gates, once all of the relevant gates have been administered on a particular qubit (mid-circuit noise is no longer relevant), this qubit no longer requires any error correction or error mitigation to work effectively. Therefore, operations can be strategically applied to maximally reduce the necessary error correction and mitigation.

Figure~\ref{fig:Tomography} b) exhibits the results from TS 3. and clearly establishes the ability of the procedure to generate a reliable response in the cost function as the energy window examined narrows and the observed changes in the cost function for various values of $\epsilon$ become more refined. Within this figure, both the energy window and the step size associated with $\epsilon$ are divided by a factor of 10. The dip in the cost function associated with the eigenenergy of interest is just as dramatic as the previous case, which uses the same number of evaluations along the energy-axis (X-axis), and verifies that an exponential increase in precision associated with this eigenvalue can be achieved using the same amount of quantum resources. However, this does not consider other factors, such as the ability to extend this algorithm to longer time scales, that effect the cost of each energy evaluation when the energy window changes in size.

Meanwhile, Figure~\ref{fig:Tomography} c) investigates the use of the TS 1. methodology to compare what happens to the cost function when 9 qubits are used in the third register (red) as opposed to 10 qubits (blue) while evaluating the eigenspectrum of a 6 qubit Hamiltonian. This plot shows that when one qubit is added to the third register, the fluctuations in the cost function are diminished by a factor of around $\sqrt{2}$, which allows for a procedure to tune the size of the fluctuations relative to the target signal. This factor of $\sqrt{2}$ results from the number of constituent states for the qubit in the second register doubling for every additional qubit in the third register~\cite{Heger2018}. 

Furthermore, when this procedure expands to analyzing 7 qubit Hamiltonians in Figure~\ref{fig:Tomography} d), it is demonstrated that the variable size of the third register can be adjusted to discern signals resulting from Hamiltonians of arbitrary size. This illustrates that an increase in the size of the Hamiltonian examined in the first register by one qubit, decreases the size of the target signal by a factor of around two and decreases the size of the fluctuations by a factor of around $\sqrt{2}$. Therefore, when one additional qubit is added to the third register for every additional qubit in the first register, the reduction in the size of the fluctuations scales with the reduction in the size of the target signal. Each of the four figures a), b), c), and d) analyze individual diagonal Hamiltonians produced using a single seed for the random number generator, but similar results extend to the use of different seeds and for eigenenergies that are not defined by the ground state energy.

Figures~\ref{fig:Tomography} e) and f) display the results for the ES 1. method. For the X-axis of these two plots, an iteration of zero corresponds to the initial state of the system before any of the operations depicted by the dashed box in Figure~\ref{fig:RodeoNoise} a) have been executed. The subsequent numbers indicate the number of times that the circuit represented by the dashed box in Figure~\ref{fig:RodeoNoise} a) has been applied where only outcomes involving all measurements of the qubit in the second register being spin down are considered (accepted shots). As opposed to the other four diagrams, these two visualizations analyze arbitrary Hermitian Hamiltonians whose entries are produced with a random number generator with the error bars within these plots being the result of averaging over outcomes involving Hamiltonians generated with five different seeds. The blue curves portray the results that inspect Hamiltonians that are 6 qubits in size while the red curves portray those for 8 qubits.

Figure~\ref{fig:Tomography} e) illustrates how the minimum energy eigenstate is amplified from the completely thermalized starting state as a function of the number of iterations when the minimum eigenenergy is used for $\epsilon$. Both curves for 6 and 8 qubits experience an exponential approach toward unity for the fidelity between the output state and the target eigenstate when a few iterations are used. Subsequently, for a larger amount of iterations, the curves asymptotically approach unity. The system with 8 qubits requires more iterations to attain a fidelity of near unity because it involves an exponentially larger Hilbert space and so the overlap between the starting state and the target state composes an exponentially smaller fraction of this space. It will be explored later in the article how the approach towards unity compares for different system sizes in the presence of noise when both systems are initialized with the same overlap between the starting state and the target state.

Finally, Figure~\ref{fig:Tomography} f) depicts how the log base 2 of the number of accepted shots that contain relevant information regarding the enhanced state scales with the number of iterations. Whether or not a shot is accepted is determined by whether all measurements of the qubit in the second register performed while executing the circuit portrayed within the dashed box in Figure~\ref{fig:RodeoNoise} a) for multiple iterations result in the qubit being spin down. For both of the curves in Figure~\ref{fig:Tomography} f), the number of accepted shots first experiences an exponential decay as expected, since each measurement involves about an equal probability of being spin up and spin down, but then asymptotically approaches a particular value. This asymptotic behavior results from the fact that the probability of the qubit in the second register to be in the spin down state approaches one as the fidelity between the state describing the qubits in the first register and the target state also approaches one~\cite{Qian2024,Choi2021,Cohen2023,Rocha2024}. Due to this interdependence, the system that analyzes a Hamiltonian size of 8 qubits attains a lower level of accepted shots when initialized in a state of equal probability across all eigenstates.

\subsection{Applications for QAOA}

\subsubsection{Discerning Eigenenergies and Eigenvectors of Max-Cut Cost Hamiltonians}
\label{DiscerningEigenenergiesAndEigenvectors}

\begin{figure*}
\centering
	\includegraphics[width=0.9\textwidth]{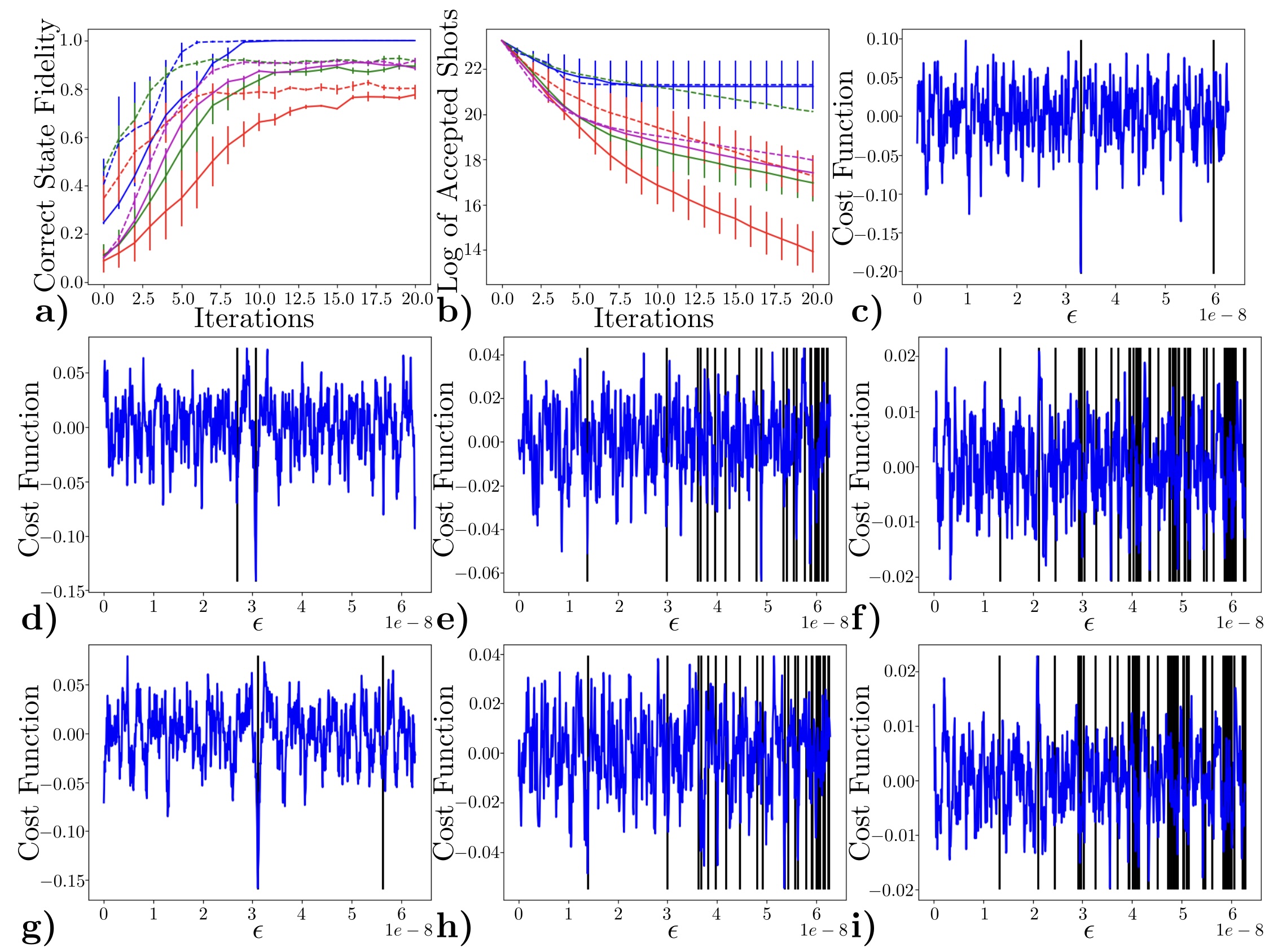}
    \caption{a) The fidelity between the post-selected wave function and the state encoding the solution of the cost Hamiltonian and b) the log of the number of accepted shots as a function of the number of iterations for NL 1. (blue), NL 2. (green and purple), and NL 3. (red). The dashed lines represent 6 qubits and the solid lines represent 8 qubits. c), d), and g) display the tomographic readings for Hamiltonians applied to 6 qubits where c) and g) are readings from the same Hamiltonian using NL 2. and NL 3., respectively, while d) analyzes a separate Hamiltonian using NL 2. e), f), h), and i) display tomographic readings for Hamiltonians applied to 8 qubits where e) and h) analyze one particular Hamiltonian and f) and i) analyze another Hamiltonian. e) and f) use NL 2., while h) and i) use NL 3. The tomographic studies c)-i) use five qubits for the third register and each of the black lines in these sub-figures denotes where all of the eigenenergies for the relevant cost Hamiltonian lie within the energy window displayed.}
    \label{fig:MAQAOATomography}
\end{figure*}

Finding solutions to combinatorial optimization problems with QAOA or MA-QAOA simply involves finding the eigenenergies and eigenstates associated with the ground state solution~\cite{Farhi2014}. Figure~\ref{fig:MAQAOATomography} illustrates how the RA can both discern information about the ground state eigenenergies and eigenvectors after a single layer of MA-QAOA, whose circuit setup is represented in Figure~\ref{fig:RodeoNoise} b), has been applied to solve the Max-Cut problem for the weighted 3-Regular graphs described in Section~\ref{MAQAOASetup}. The state of the qubits after the MA-QAOA algorithm has been applied and before the execution of the RA is generated through optimizing the MA-QAOA parameters with a local minimizer that uses the L-BFGS-B method.

Figure~\ref{fig:MAQAOATomography} a) illustrates how the fidelity between the output state and the eigenvectors corresponding to the ground state solutions is enhanced as a function of the number of iterations that the processes depicted within the dashed box in Figure~\ref{fig:RodeoNoise} a) are employed. Again, the iteration number indexed by 0 indicates that these processes have not been applied and the subsequent numbers indicate the number of times that these processes are repeated. The blue curves use noise defined by NL 1., the green and purple curves use NL 2., and the red curves use NL 3. The dashed lines are for problems containing 6 nodes, while the solid lines are for problems containing 8 nodes. The error bars are taken over 5 problem examples that are generated randomly. The outcomes clearly show that the RA is able to enhance the fidelity of the output wave function for all noise levels with a fidelity of unity being ultimately obtained for zero noise as well as a maximum possible fidelity that moderately decays with increasing noise. Moreover, the difference in maximum fidelities obtained for problems analyzing 6 and 8 nodes decays as the noise level decays.

Figure~\ref{fig:MAQAOATomography} b) displays the log base 2 of the number of accepted shots for the post-selection provided by the RA where the data depicted with the various colors as well as the dashed versus solid lines corresponds to the same data in Figure~\ref{fig:MAQAOATomography} a). Unsurprisingly, the number of accepted shots decays as the number of iterations increases, but the simulations that involve zero noise experience a plateau after a certain number of iterations, whereas the simulations that use NL 2. and NL 3. for the noise continue the decay as the iterations increase; albeit at a slower rate after a certain threshold. This is because the fidelity between the output state of the RA and the target state becomes exactly one for the simulations involving zero noise, which means that after a certain number of iterations, the qubit in the second register is always measured as being spin down and no more shots are rejected. Meanwhile, the simulations that involve noise are never able to achieve a perfect fidelity between the output state and the target state, which means that as the number of iterations increase, the qubit in the second register retains a minimum probability for being measured in the spin up state and shots continue to be rejected after each iteration.

From immediate observation, it appears that the red and green curves in Figure~\ref{fig:MAQAOATomography} b) demonstrate that problems involving 8 nodes use significantly more resources than those involving 6 nodes. However, this is a result of the fact that the local optimizer for the MA-QAOA algorithm generates a state that has a much higher fidelity on average with the target state when a problem involving 6 nodes is solved as opposed to 8 nodes, which can be seen with the corresponding curves at the zeroth iteration in Figure~\ref{fig:MAQAOATomography} a). In both Figures~\ref{fig:MAQAOATomography} a) and b), the purple curves involve simulations where the system is initialized to have a fidelity of 0.1 with the target state without involving the MA-QAOA algorithm. It can be seen that these curves attain a fidelity equivalent to that of the green curves in a) and use nearly the same amount of quantum resources in b) regardless of whether they represent a 6 node or 8 node problem. The slight increase in resources that the problems involving 8 nodes use is a result of the noise applied to the system. This indicates that if the fidelity of the wave function before the RA has been applied and the target state remains roughly constant (perhaps decreasing somewhat) as problem size increases, then the increase in problem size should not result in an increase in quantum computational resources that is too large to yield practical benefits. Figure~\ref{fig:MAQAOAFidelity} in the appendix demonstrates that if the L-BFGS-B optimization method is utilized appropriately, then the fidelity between the wave function produced by a single layer of MA-QAOA and the target state can decay relatively slowly as problem size increases.

For the remaining sub-figures, Figures~\ref{fig:MAQAOATomography} c) and d) provide tomographic readings enabled by the RA for two different cost Hamiltonians that are applied to 6 qubits (each qubit corresponds to a node of the problem graph) using noise defined by NL 2., while e) and f) provide tomographic readings for two different cost Hamiltonians applied to 8 qubits using noise defined by NL 2. Sub-figures g), h), and i) apply noise defined by NL 3. to the same problems and circuits given in sub-figures c), e), and f), respectively. The values along the X-axis for sub-figures c)-i) have a maximum value ($\epsilon_f$) that is given by the expectation value of the wave function resulting from MA-QAOA with respect to the cost Hamiltonian and a minimum value ($\epsilon_i$) of 0. Again, the original cost Hamiltonian is scaled to have a minimum value of 1 and the values along the X-axis are scaled according to the translations from $\hat{\mathrm{H}}_\mathrm{C}$, $\epsilon_i$, and $\epsilon_f$ to $\hat{\mathrm{H}}_\mathrm{C,1}$, $\epsilon^\prime_i$, and $\epsilon^\prime_f$, respectively, and subsequently from $\hat{\mathrm{H}}_\mathrm{C,1}$, $\epsilon^\prime_i$, and $\epsilon^\prime_f$ to $\hat{\mathrm{H}}_\mathrm{C,2}$, $\epsilon^{\prime\prime}_i$, and $\epsilon^{\prime\prime}_f$, respectively.

Sub-figures c), e), g), and h) demonstrate that when a single layer of MA-QAOA is able to generate a large enough overlap between the resulting wave function and the target ground state, the cost function from the tomographic analysis (the degree to which the measurements of the qubit in the second register result in spin down versus spin up outcomes) clearly exhibits a reduction in value that exactly coincides with the location of the ground state energy. Moreover, the responses of the cost function experience substantial robustness to noise as seen with sub-figures g) and h) when comparing with sub-figures c) and e). However, sub-figures d), f), and i) reveal that when there is not a large enough overlap between the resulting wave function and the target ground state, the cost function may not exhibit a clear reduction in value associated with the ground state eigenenergy, but will exhibit a clear reduction in value associated with some of the higher (but still relatively low overall) energy states. This makes it necessary to either better resolve the cost function at locations within the energy window where the ground state energy occurs or make use of the higher energy states where the cost function demonstrates a clear reduction in value.

For these results to add benefit to the already established techniques, they unquestionably need to offer computational cost savings to acquire a certain solution quality either in terms of reducing the required shot counts, reducing the algorithmic complexity, or both. Fortunately, the data in Figure~\ref{fig:Tomography} f) and Figure~\ref{fig:MAQAOATomography} b) show that when the number of iterations of the standard RA becomes large for the noiseless limit, the fraction of the number of accepted shots divided by the total number of shots becomes equivalent to $|\alpha_{tar}|^2$, where $|\alpha_{tar}|^2$ is the probability for the initial wave function to collapse to the target state(s)~\cite{Cohen2023}. 

Meanwhile, the number of shots ($s$) required to attain a $(1-\zeta)$ confidence of observing an outcome that has probability $F$ is given by the equation
\begin{equation}
s = \frac{\mathrm{log}(\zeta)}{\mathrm{log}(1-F)}.
\end{equation}
which allows for states generated by MA-QAOA that are then enhanced by the RA to arrive at meaningful solutions using significantly fewer shots than simply reading off these MA-QAOA solutions that are not enhanced by the RA~\cite{Vikstaal2020}. Moreover, processes such as Hamming weight phasing and phase kickback can potentially allow for the multi-controlled phase gates and multi-controlled unitaries as well as the multiple iterations of the RA to be administered using far fewer qubits and gates than the circuits depicted in Figure~\ref{fig:RodeoAlgorithm} a), Figure~\ref{fig:RodeoAlgorithm} b), and Figure~\ref{fig:RodeoNoise} a)~\cite{Kivlichan2020,Jones2013}. This can substantially reduce the amount of error correction required compared to with MA-QAOA, but this is left as future work.

\subsubsection{Reducing Fluctuation Size}
\label{ReducingFluctuationSize}

\begin{figure*}
\centering
	\includegraphics[width=0.9\textwidth]{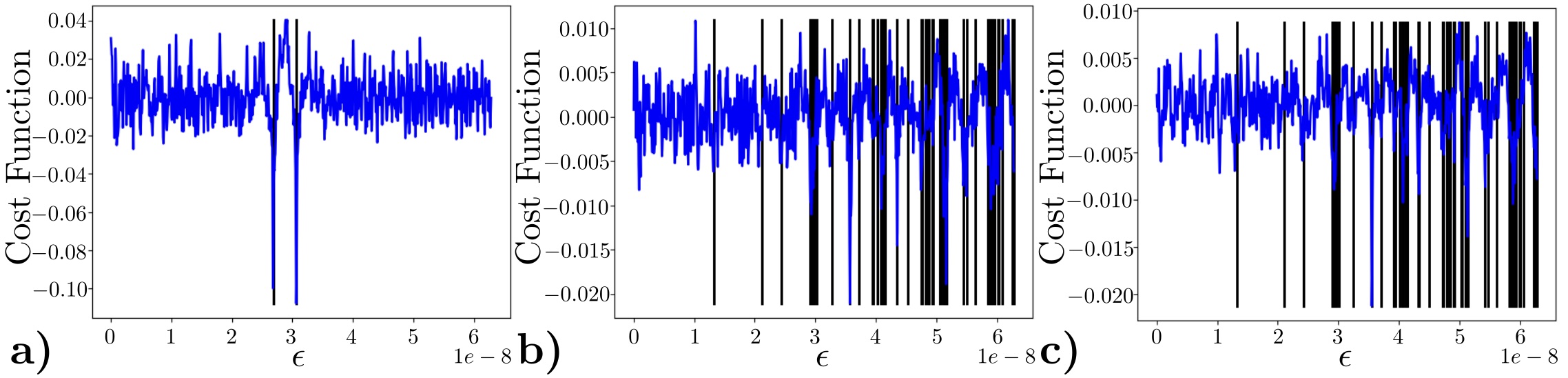}
    \caption{a), b), and c) use the same Hamiltonians and noise levels as Figures~\ref{fig:MAQAOATomography} d), f), and i), respectively, but have 7 qubits in the third register as opposed to 5.}
    \label{fig:MAQAOATomographyMoreQubits}
\end{figure*}

For the RA to solve every problem it is tasked with, then it would be beneficial to enhance the types of solutions that are exemplified in Figures~\ref{fig:MAQAOATomography} d), f), and i). Adding qubits to the third register and therefore increasing the degree of interference as well as fluctuation reduction of the cost function is the logical next step for achieving this effectively. Figures~\ref{fig:MAQAOATomographyMoreQubits} a), b), and c) display how the cost function is altered when the RA is applied to the same setups in Figures~\ref{fig:MAQAOATomography} d), f), and i), including using the same MA-QAOA angles, and involves 7 qubits in the third register as opposed to the original 5.

All of these examples clearly validate the efficacy of adding qubits to the third register as well as increasing interference to reduce the size of the fluctuations present in the cost function; thus, allowing for the target signal to be better resolved. Unsurprisingly, the visual effect on the cost function is more dramatic for smaller problems than for larger ones. However, Figures~\ref{fig:MAQAOATomographyMoreQubits} b) and c), which involve cost Hamiltonians applied to 8 qubits, also exhibit a response that is clearly more distinguishable than the setup involving 5 qubits in the third register. As the number of qubits in the third register increases, Figure~\ref{fig:MAQAOATomographyMoreQubits} verifies that responses that result from eigenstates that have a weak overlap with the wave function being analyzed can be more definitively discerned.

\subsubsection{Analyzing Narrower Energy Windows}

\begin{figure*}
\centering
	\includegraphics[width=0.9\textwidth]{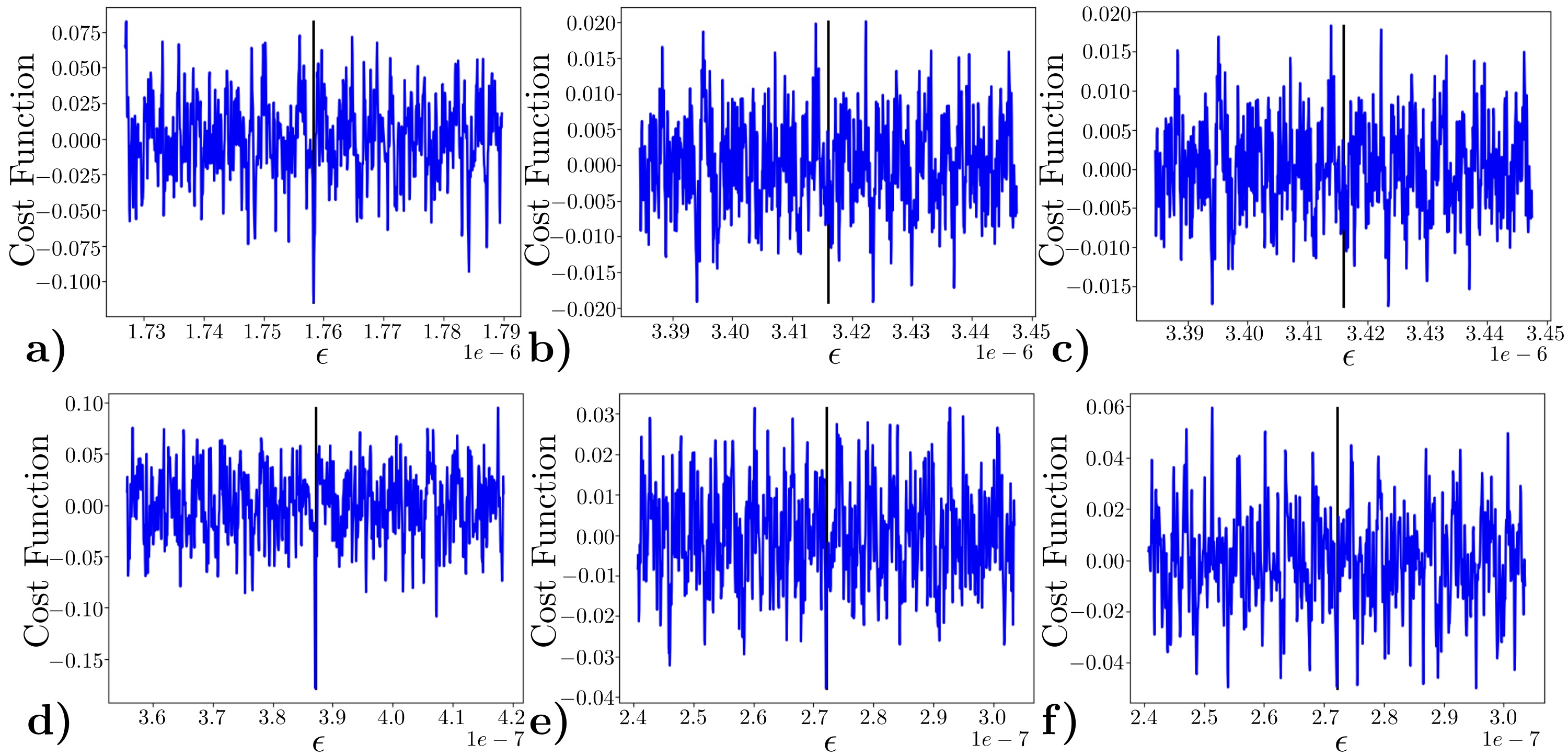}
    \caption{a), b), c), d), e), and f) use the same Hamiltonians and noise levels as Figures~\ref{fig:MAQAOATomography} d), f), i), g), e), and h), but use narrower energy windows.}
    \label{fig:MAQAOATomographyNarrowerEnergy}
\end{figure*}

The other useful facet of the RA is the ease with which the algorithm is able to transition between energy windows for Hamiltonians whose time evolution does not affect the actual runtime of the algorithm. Figure~\ref{fig:MAQAOATomographyNarrowerEnergy} both tests how transitions between energy windows improve the ability to resolve weak signals and confirms that the RA is able to provide an exponential increase in the precision that the eigenvalues of the cost Hamiltonian are determined while only requiring a linear increase in quantum resources. Figures~\ref{fig:MAQAOATomographyNarrowerEnergy} a), b), and c) tests how narrower energy windows can better resolve weak signals where the same problem setups as those analyzed in Figures~\ref{fig:MAQAOATomography} d), f), and i), respectively, are used. Again, the same problem setup also includes analyzing the same graph and using the exact same angles for MA-QAOA. 

If $\lambda_0$ defines the ground state eigenenergy and $\lambda_1$ defines the first excited state, then one of the terms that defines the energy window is $\Delta_\lambda=\lambda_1-\lambda_0$. The energy window for the 6 qubit problem in Figure~\ref{fig:MAQAOATomographyNarrowerEnergy} a) is given by $\epsilon_i=\lambda_0-\Delta_\lambda/8$ and $\epsilon_f=\lambda_0+\Delta_\lambda/8$, whereas the energy windows for the 8 qubit problems in Figures~\ref{fig:MAQAOATomographyNarrowerEnergy} b) and c) are given by $\epsilon_i=\lambda_0-\Delta_\lambda/64$ and $\epsilon_f=\lambda_0+\Delta_\lambda/64$. While the enhancement in the target signal is very noticeable for the 6 qubit problem, this enhancement is not nearly as clear for the 8 qubit problems, which is problematic given the degree to which the energy window was narrowed. This indicates that these methods do not represent an effective strategy for better discerning these signals, particularly when the increase in the cost of quantum resources is considered.

Nevertheless, it is also crucial to ascertain whether narrower energy windows can also deliver an exponential increase in precision given a linear increase in quantum resources when strong enough signals are studied. This will determine whether the RA can enhance the solutions associated with a full range of graphs, whose structure can be characterized by various levels of connectivity, a wide array of possible weights, and a continuous range of possible ground state eigenvalues. Figures~\ref{fig:MAQAOATomographyNarrowerEnergy} d), e), and f) establish that this can be accomplished when the same problem setups as those in Figures~\ref{fig:MAQAOATomography} g), e), and h) are examined. Figures~\ref{fig:MAQAOATomographyNarrowerEnergy} d), e), and f) analyze an energy window given by $\epsilon_i=\lambda_0-\Delta_\lambda/10$ and $\epsilon_f=\lambda_0+\Delta_\lambda/10$ and clearly illustrate a strong response in the cost function that occurs at the exact location of the ground state eigenvalue. 

Due to the fact that 1,000 different energy points were evaluated along the X-axis for Figures~\ref{fig:MAQAOATomography} g), e), and h) as well as Figures~\ref{fig:MAQAOATomographyNarrowerEnergy} d), e), and f) and each evaluation entails around the same quantum computational expense, this response validates that an increase in precision of around an order of magnitude has been achieved while using the same amount of quantum resources as the previous energy window. However, Figure~\ref{fig:MAQAOATomographyNarrowerEnergy} f), which uses noise defined by the NL 3. model, does not yield a response that is as discernible as Figure~\ref{fig:MAQAOATomographyNarrowerEnergy} e), meaning that higher levels of noise may degrade the signal too much to provide useful information. If factors such as coherent angle errors are to be considered along with the relative ease with which modular angles can be calculated, then each energy window will involve a shift of the target signal, which will slow the degree to which subsequent energy windows can be diminished in size~\cite{Quiroz2025,Brent2011}.

\subsubsection{Integrating Both Versions of the RA}
\label{IntegratingBoth}

\begin{figure*}
\centering
	\includegraphics[width=0.9\textwidth]{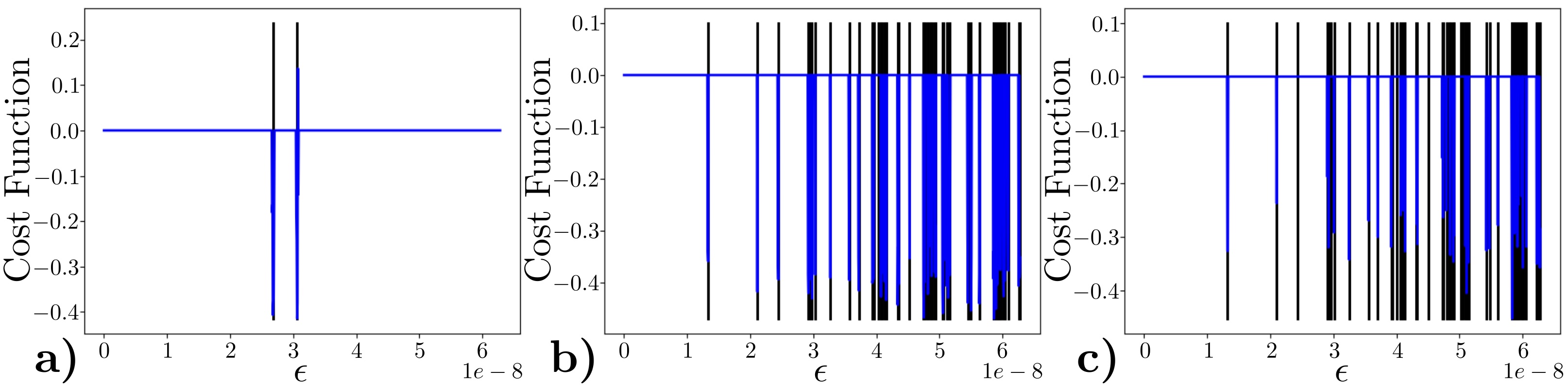}
    \caption{a), b), and c) use the same Hamiltonians and noise levels as Figures~\ref{fig:MAQAOATomography} d), f), and i), respectively. First, the enhancement strategies are used to strengthen the response and then the tomographic readings harness this reinforcement.}
    \label{fig:ESTS}
\end{figure*}

While Section~\ref{ReducingFluctuationSize} confirms that adding more qubits to the third register allows for weaker signals to be definitively identified, the number of shots required to procure this signal scales according to the standard quantum limit and necessitates that the number of shots scales proportionally with the inverse square of the size of the signal of interest~\cite{BenattiNoise}. However, in the noiseless limit, the ratio of accepted shots to total shots for the ESRA becomes equivalent to $|\alpha_{tar}|^2$ where $|\alpha_{tar}|^2$ is the fidelity between the wave function of interest and the target state~\cite{Cohen2023}. Therefore, the component of the wave function that gives rise to the signal used to decipher information about the eigenenergies can be amplified using a number of shots that becomes more similar to being inversely proportional to this initial fidelity as opposed to invoking a shot scaling that obeys the standard quantum limit to measure the unamplified signal.

Thus, several iterations of the ESRA can amplify the signal of interest before the TSRA use relatively few shots to obtain a reading of the strengthened response. When characterizing this construction within the context of Figure~\ref{fig:RodeoNoise}, first the output of one layer of MA-QAOA shown in Figure~\ref{fig:RodeoNoise} b) is used to form the input represented by the green box labeled by the letter $\mathrm{S}$ for the first register in Figure~\ref{fig:RodeoNoise} a); after which, the gates in the dashed box in Figure~\ref{fig:RodeoNoise} a) are repeated 20 times to apply the ESRA for 20 iterations. Subsequently, a single layer of the TSRA composed of all of the gates in all three registers of Figure~\ref{fig:RodeoNoise} a) are administered where the output of the ESRA form the input represented by the green box labeled by the letter $\mathrm{S}$ for the first register, but the equivalent operation for the third register (green box) subjects all of the relevant qubits to Hadamard gates.

As with the instances of the TSRA described in Section~\ref{DiscerningEigenenergiesAndEigenvectors}, the Hamiltonian ($\hat{\mathrm{H}}_{\mathrm{C},2}$) used is given by the value $\epsilon_f$, which is the expectation value of the wave function with respect to the cost Hamiltonian for the relevant MA-QAOA angles, and the value $\epsilon_i$ of zero along with their respective translations to $\epsilon^{\prime\prime}_f$ and $\epsilon^{\prime\prime}_i$. However, unlike other instances of the ESRA, these procedures also use the same Hamiltonian ($\hat{\mathrm{H}}_{\mathrm{C},2}$) as for the TSRA where both cases use timings formulated with Equation~\ref{TimingEquation}. This is because the Hamiltonian ($\hat{\mathrm{H}}_{\mathrm{C},1}$) causes small differences in the value for $\epsilon$ used to have dramatic consequences on whether particular eigenstates are amplified or abated, which becomes problematic when sweeping over discretely spaced positions in energy space.

As with Figures~\ref{fig:MAQAOATomographyMoreQubits} and~\ref{fig:MAQAOATomographyNarrowerEnergy}, Figures~\ref{fig:ESTS} a), b), and c) investigate the same weighted, 3-Regular graphs, the same MA-QAOA parameters, same number of qubits (5) in the third register, and the same noise parameters as Figures~\ref{fig:MAQAOATomography} d), f), and i), respectively. There are 1,000 equidistant points in energy space along the X-axis for each diagram and each point involves using 100,000 shots. These graphs display a considerable drop in the cost function that is in sharp contrast with Figures~\ref{fig:MAQAOATomography},~\ref{fig:MAQAOATomographyMoreQubits}, and~\ref{fig:MAQAOATomographyNarrowerEnergy}, while potentially offering a cost saving in terms of shots. In order to prevent large fluctuations that could occur when the number of shots accepted by the ESRA is small, all cases where the number of accepted shots is less than 20 automatically causes the cost function defined by Equation~\ref{costfunction} to be set to zero. However, most cases where the cost function is zero is a result of there being zero accepted shots. Higher noise levels result in fewer shots being accepted, which will ultimately warrant more shots to be taken for a given point on the X-axis for even higher levels of noise.

\subsubsection{Unweighted 3-Regular Graphs}

\begin{figure*}
\centering
	\includegraphics[width=0.9\textwidth]{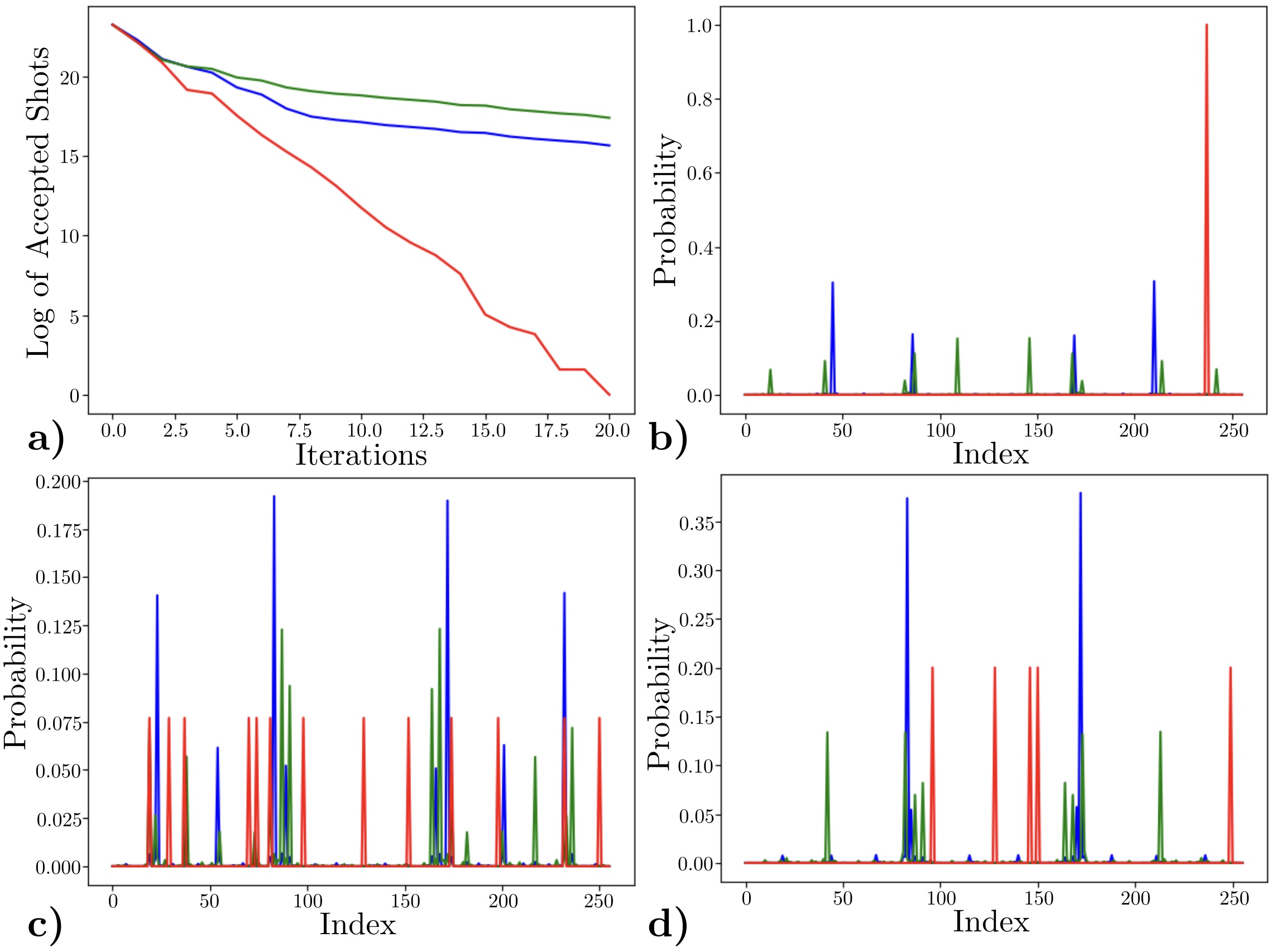}
    \caption{The blue, green, and red curves depict solutions corresponding to the ground state, the first excited state, and an energy below the ground state, respectively, when the eigenstate enhancement methods of the RA are used. a) portrays the log base 2 of the number of accepted shots as a function of the number of iterations. b), c), and d) display the probabilities associated with the output wave function for each of the possible eigenstates labeled by the index number after MA-QAOA has been performed along with 20 iterations of the RA. a) and b) give solutions associated with the Max-Cut problem for the same unweighted, 3-Regular graph whereas c) and d) give solutions for two additional unweighted, 3-Regular graphs.}
    \label{fig:MAQAOARodeoUnweighted}
\end{figure*}

The RA also has the capability of enhancing the solutions associated with some types of Max-Cut problems without actually requiring knowledge of the eigenspectrum of the relevant cost Hamiltonian. This is because the cost Hamiltonians associated with many types of Max-Cut problems do not actually involve a large number of eigenvalues and this can be harnessed to remove the necessity of the tomographic methods provided by the RA. The eigenvalues that compose the Hamiltonians for unweighted regular, graphs are always in the form of integers and have a maximum possible value of $\frac{d n}{2}$ where $d$ is the degree of the graph and $n$ is the number of nodes~\cite{Bravyi2022}. Since the number of possible eigenvalues increases linearly with the number of nodes as well as the degree of the graph, it becomes computationally efficient to simply iterate over possible eigenvalues to determine if they are associated with a particular solution and the solution associated with the largest cut provides the true Max-Cut solution for the particular graph of interest. Due to the fact that much smaller time scales are needed for the traditional RA to solve these problems, coherent angle errors are not expected to have nearly the same consequences as for the extended version of the RA~\cite{Quiroz2025}.

Figure~\ref{fig:MAQAOARodeoUnweighted} displays the different behaviors associated with the enhancement mechanisms of the RA after applying a single layer of MA-QAOA where the noise is defined by NL 2. The blue, green, and red curves signify the results for the ground state solution (with eigenvalue $\lambda_0$), the first excited state (with eigenvalue $\lambda_1$), and a test eigenstate with energy below the ground state (with eigenvalue $\lambda_0-1$), respectively. Figure~\ref{fig:MAQAOARodeoUnweighted} a) illustrates how the number of accepted shots scales with the number of iterations for the solutions related to the three eigenvalues of interest when analyzing a particular unweighted 3-Regular graph. The solutions corresponding to the ground state (blue) as well as the first excited state (green) show a relatively small rate of decay in the number of accepted shots as the number of iterations increases. The ground state solution demonstrates a reduction in the number of accepted shots compared to the first excited state, which is simply explained by a larger overlap between the wave function generated from MA-QAOA with the first excited state compared with the ground state. When a value for $\epsilon=\lambda_0-1$ is used for the ESRA, the red curve demonstrates that the number of accepted shots decays exponentially with the number of iterations, which is the distinctive characteristic for an eigenenergy that is not present in the relevant cost Hamiltonian.

Meanwhile, Figures~\ref{fig:MAQAOARodeoUnweighted} b), c), and d) illustrate the probabilities associated with each of the possible eigenstates (where each of the eigenstates are labeled by an index number that is given on the X-axis) after 20 iterations of the enhancement by the RA for three separate cost Hamiltonians defined by three separate unweighted, 3-Regular graphs. The graphs evaluated for Figures~\ref{fig:MAQAOARodeoUnweighted} a) and b) are the same, while those for c) and d) represent two additional cases. When the Max-Cut solutions are represented in binary (where nodes labeled 1 are in one set of nodes and those labeled 0 are in another set), equivalent solutions can be found by simply interchanging the 0's with 1's and vice versa~\cite{Tate2025,Shaydulin2021}. As a result, the solutions corresponding to eigenvalues that do compose the relevant cost Hamiltonian (blue and green curves) have a probability structure that is symmetric about the middle point of the X-axis. However, the data corresponding to the eigenvalue not present in the relevant cost Hamiltonian (red curve) generates states with high probability that occur in random positions along the X-axis and exhibit no symmetry whatsoever. 

Therefore, the symmetry in the probability distributions associated with each of the eigenstates about the middle point of the X-axis as well as the slow decay of the number of accepted shots with the number of iterations are two signs that the eigenvalue being studied is a potential solution; whereas an asymmetry in the probability distribution along with an exponential decay in the number of accepted shots signifies that there is no solution to the problem being studied corresponding to the particular eigenvalue inputted for $\epsilon$. If an eigenvalue associated with a particular cut size proves to be a valid solution and if eigenvalues associated with larger cut sizes are not valid solutions, then the cut with the largest size has been found.

\subsubsection{Circumventing Readout Noise}

\begin{figure}
\centering
	\includegraphics[width=0.9\columnwidth]{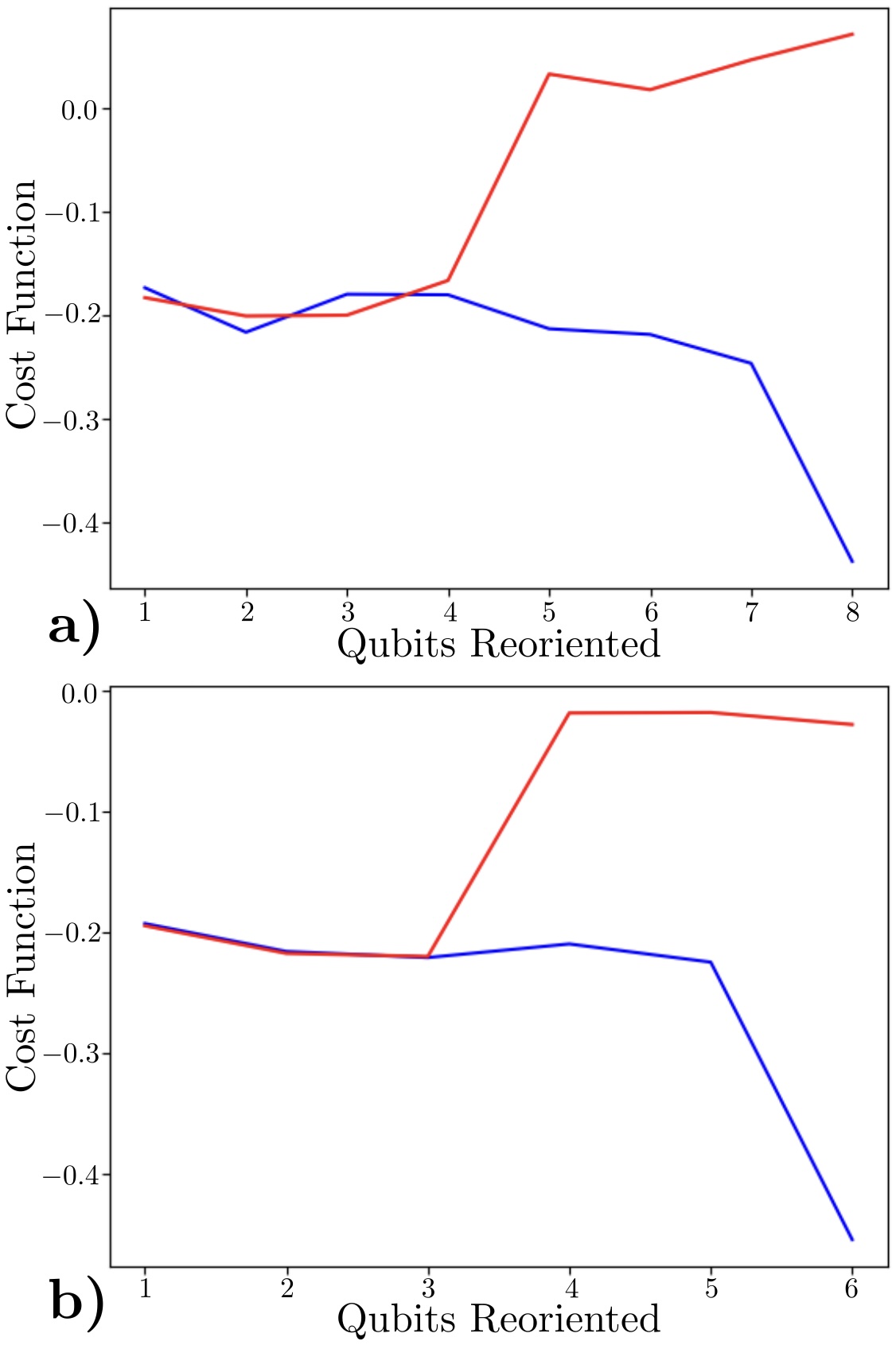}
    \caption{Cost function response used to verify if readout errors occurred on individual qubits. Noise is given by NL 2. and the signal is attained with 1,000,000 shots for each point along the X-axis. a) uses 8 qubits and b) uses 6 qubits.}
    \label{fig:ReadoutCheck}
\end{figure}

Once QAOA and/or the RA have arrived at their solution state, readout noise can be detrimental to distinguishing what the solution state actually is~\cite{Maciejewski2021}. As the number of qubits or nodes that define the problem grows linearly, it becomes exponentially less probable for the bit string reading to correspond to the solution state. If $n_a$ is the number of qubits/nodes that define the problem, $e_r$ is a readout error rate that is uniform across all qubits, and $P_{r,i}$ is the probability of reading out the correct bit string in the absence of readout error, then the probability of reading out the correct bit string in the presence of readout error ($P_{r,f}$) becomes:
\begin{equation}
P_{r,f} = P_{r,i}\times (1-e_r)^{n_a}.
\end{equation}
Methods involving confusion matrices or majority vote qubit measurements result in a cleaner solution, but this requires an exponential increase in quantum resources for each qubit added for the first case or a high fidelity between the final wave function and the solution state as well as adding many ancilla qubits and/or runtime for the second case~\cite{Bravyi2021,Polloreno2025,Peters2023,Xue2020}.

Figure~\ref{fig:ReadoutCheck} reveals how readout errors can be corrected for by first amplifying the solution state resulting from MA-QAOA using the ESRA and then applying the TSRA. First, a single layer of MA-QAOA is used, then 20 iterations of the ESRA, and the cost function depicted in the figure is given by Equation~\ref{costfunction} after subsequently administering the TSRA with 7 qubits in the third register and measuring the qubit in the second register. Furthermore, after the execution of the ESRA and before the TSRA, one or several of the qubits that give the solution of the problem can be reset and then entirely oriented in the $|\downarrow\rangle$ or $|\uparrow\rangle$ states, while the rest of the qubits remain in the state given by the ESRA. Without the reorientation steps and if the Hamiltonian used for the ESRA becomes $\hat{\mathrm{H}}_{\mathrm{C},1}$, while the TSRA uses $\hat{\mathrm{H}}_{\mathrm{C},2}$, then this protocol becomes equivalent to that in Section~\ref{IntegratingBoth}.

If the selected qubits are reoriented in a manner that corresponds to a solution to the problem, then the state of these qubits along with the state of the qubits not reoriented will cause the tomographic version of the RA to induce a net spin down bias on the qubit in the second register when the appropriate eigenenergy is used; otherwise, no net bias will be induced. Therefore, qubits can be iterated over individually, oriented entirely into specific states, and if these orientations yield no net bias, the qubits can be reoriented; otherwise, they can iteratively be used to arrive at the solution state.

Figures~\ref{fig:ReadoutCheck} a) and b) examine weighted, 3-Regular graphs where a) studies a graph composed of 8 qubits/nodes and b) studies a graph composed of 6 qubits/nodes. The solutions for the six node graph are represented by the bit strings $'010001'$ and $'101110'$, whereas the solutions for the eight node graph are represented by the bit strings $'01100011'$ and $'10011100'$. The blue curves represent cases where qubits have been reoriented according to one of the solutions to the relevant graph and the red curves represent cases where one of the qubits becomes oriented in the wrong state (a faulty solution). The numbers along the X-axis give the number of qubits that have been reoriented into a particular state as opposed to remaining as the wave function resulting from MA-QAOA and the ESRA. For the six node graph, the solution used is given by $'010001'$ and the faulty solution is given by $'010101'$, whereas for the eight node graph, the solution used is given by $'01100011'$ and the faulty solution is given by $'01101011'$.

The curves affiliated with the true solutions for both the six and eight node graphs attain a value for the cost function of around $-0.25$ with deviations being due to noise. This is because when the value for $\epsilon$ is set equal to an eigenenergy of an eigenstate that composes the entirety of the state that exists in the first register of qubits, the value of the cost function becomes $-0.5$ and solutions to weighted, Max-Cut problems with non-integer weights almost always have two solutions, which brings the value of the cost function to $-0.25$. The qubits that have been reset and reoriented according to one of the solutions align with one of the constituent states that compose the mixed state that still defines the qubits that have not been reoriented and biases the qubit in the second register towards being spin down when the appropriate eigenenergy is used for the extended version of the RA. However, since only one solution is chosen out of the two, the reoriented qubits do not align with the other constituent state to form the ground state eigenvector, which results in a net bias of around zero for the qubit in the second register. Therefore, the average impact of the two constituent states on the cost function becomes $-0.25$. When all of the qubits have been reset to the proper orientation of one of the solutions, the value for the cost function is around $-0.5$ with deviations being due to the impact of noise.

When the qubits in the first register are reoriented according to the faulty solution, similar responses in the cost function are observed for the first few reorientations due to the fact that the faulty solution only differs by one bit flip from the actual solution. Once the faulty reorientation is applied, the magnitude of the cost function drops to around zero. The reason is that the reoriented qubits no longer align with any of the constituent states of the qubits that have not been reoriented in a manner that forms the ground state and no net bias is measured for the qubit in the second register of the extended RA. Thus, once the solution state grows to near unity due to the ESRA, qubits within the first register can be iterated over, reoriented, and if the cost function is measured to be around zero, the current qubit of interest can be flipped; otherwise, the iteration can move to the next qubit. This allows for a process for correcting readout errors whose resource requirements scale much better than exponentially with the number of qubits and allows for solutions to be read from MA-QAOA instances that produce a highly noisy wave function.

\section{Discussion}

This work shows that the strengths of MA-QAOA and the RA can be combined to more effectively solve combinatorial optimization problems on quantum computers. MA-QAOA effectively steers the wave function from one representing a superposition of all possible solutions to one that encodes the solution of the problem to be solved. However, this can require a large number of layers in order to allow the MA-QAOA algorithm to evolve to the ground state of the cost Hamiltonian that represents the problem, which subjects the algorithm to greater amounts of noise and degrades the solution~\cite{Gaidai2024,Herrman2022}. Alternatively, the RA demonstrates the ability to exponentially enhance the solution states, but requires a large enough overlap between the input wave function and the target solution state to operate efficiently~\cite{Choi2021,Qian2024,Cohen2023,Rocha2024}. 

Numerical simulations demonstrate that relatively few layers of QAOA based algorithms can enhance the overlap of the wave function with the target state to a large enough extent that the RA can further amplify this target state in an efficient manner. Moreover, the hybrid of the two algorithms can enhance the fidelity between the output wave function and the target state to near unity even in the presence of relatively large levels of bit flip, phase flip, and depolarizing noise, which can significantly reduce the resource requirements of error correction, but can come at considerable cost in terms of the number of shots that are accepted~\cite{Dam2023,Google2025,Cohen2023}.

One contribution of this research is to add a third register of qubits to the original formulation of the RA, which becomes useful for obtaining tomographic readings of eigenvalues for Hamiltonians of any arbitrary size. Information about the eigenvalues of the Hamiltonian being studied can be discerned by reading the spin down versus spin up bias of the single qubit in the second register that results when various test eigenvalues are used~\cite{Choi2021,Qian2024,Cohen2023,Rocha2024}. The qubits in the third register allow for interference between multiple signals to be harnessed to better resolve the spin down versus up bias associated with the target eigenstate(s) where more qubits in the third register allow for fluctuations in the resulting measured bias to be exponentially reduced. However, this requires the shot count cost to scale according to the square of the desired precision according to the standard quantum limit~\cite{BenattiNoise} or linearly (to be optimistic) with the desired precision according to Heisenberg scaling~\cite{Tanaka2021}, which highlights the necessity of the MA-QAOA algorithm to yield a large enough overlap with the target state. 

The simulations of this extended circuit confirm that tomographic readings are robust to high levels of noise applied both before and after the main circuit has been executed. In addition, when cost Hamiltonians that solve combinatorial optimization problems are analyzed, the RA can achieve an exponential increase in eigenvalue precision with a linear increase in quantum resources through narrowing the energy window that the RA sweeps over and sweeping over a similar number of data points for the cost function (while using an algorithm that is about as expensive for smaller energy windows as for larger energy windows). This becomes possible with cost Hamiltonians that solve combinatorial optimization problems because these Hamiltonians can be easily time evolved to arbitrarily long time scales due to the simplicity with which the angles for the relevant Z-rotations and ZZ-rotations can be calculated through the use of modular arithmetic~\cite{Brent2011}.

Combining MA-QAOA with the RA risks having the MA-QAOA algorithm generate a poor overlap between the target state and the state that is optimized by the RA. For the tomographic aspects of the RA, this can be accounted for by adding more qubits to the third register, which can result in more quantum resources being used, or by obtaining the best optimization results from several runs of an optimizer (as seen in Figure~\ref{fig:MAQAOAFidelity}). The traditional and extended versions of the RA can be used together to first boost the strength of the target signal and then allow the process of reading information regarding the eigenvalues to be more efficient in terms of shot count, which is no longer constrained by the standard quantum limit to measure the unenhanced signal~\cite{Cohen2023}. The use of these two tools together can also be formulated to check whether readout errors have occurred on individual qubits.

For various problems, such as the Max-Cut problem applied to unweighted, 3-Regular graphs, the tomographic determination of the ground state eigenvalue can be bypassed altogether due to the fact that the cost Hamiltonians associated with these problems involve relatively few eigenvalues. Specifically, for finding the maximum cut of unweighted, 3-Regular graphs, eigenvalues of interest, which take the form of integers, can simply be iterated over until the most optimal solution is found after the solutions associated with each of these eigenvalues are exponentially enhanced. The symmetries associated with the probabilities of the states enhanced by the RA as well as the decay rate of the number of accepted shots as a function of the number of iterations can determine whether a particular eigenvalue is associated with a real solution of the problem being queried and the most optimal solution can be selected based on the most extreme value of a valid eigenvalue.

Together, all of these methods provide effective strategies for producing high-fidelity solutions to combinatorial optimization problems on quantum computers that are subject to levels of noise that are substantially higher than what is normally expected for logical qubits that solve useful problems~\cite{Omanakuttan2025,He2026}. For future research, it would be beneficial to address the issues that weaken this hybrid approach, which are the overlap that the MA-QAOA algorithm generates with the target state and the amount of resources demanded by the RA approaches compared with employing additional layers of MA-QAOA. One approach to mitigate the initial overlap problem is to use the hybrid algorithm to efficiently discern some of the higher (but still low overall) energy states and use these higher energy states along with warm starting methods to move towards the true solution more gradually. Warm-starting methods are already well established in the QAOA field and have proven to arrive at the ground state solution more effectively; albeit with warm-starts that are calculated using classical methods~\cite{Tate2023}.

With respect to efficiently using quantum resources, it would also be advantageous to develop methods to construct the controlled unitaries in ways that reduce the number of quantum gates. Methods such as Hamming weight phasing and phase kickback can potentially be used to logarithmically reduce the number of gates required by both the traditional RA implemented over several iterations and the extended version of the RA by allowing controlled rotations and/or multiple iterations to be applied with far fewer qubits~\cite{Kivlichan2020,Jones2013}. This could clearly exemplify the feasibility of using the RA instead of adding more layers of MA-QAOA or using other approaches, such as QAOA combined with amplitude amplification~\cite{Omanakuttan2025,Herrman2022,Gaidai2024}. While these initial results appear promising, a meaningful amount of work still needs to be embarked upon to explore the full range of merits.

\section{Conclusion}

This paper reveals that spectral filtering can be used to enhance the solutions to combinatorial optimization problems acquired through variational quantum algorithms. Multi-Angle QAOA (MA-QAOA) is used to amplify the fidelity between the starting state and the solution (ground) state, whereas the Rodeo Algorithm (RA) is used to purify this state further while also curtailing the number of required layers. This hybrid approach is able to bring the fidelity between the final state and the solution state close to unity even in the presence of moderate levels of simulated bit-flip, phase-flip, and depolarizing noise. However, these results also involve potentially substantial levels of post-selection cost, which need to be considered to clarify the overall benefits of the approach.

The addition of a third register to the RA, engenders the algorithm the ability to generate interference between different responses that involve different timings so that responses corresponding to eigenvalues of the cost Hamiltonian of interest can be more clearly discerned. When this extended version of the RA uses progressively narrower energy scans that focus on the eigenenergy of interest, an exponential increase in the precision for determining this eigenenergy can be obtained. Simulations show that the RA can be used to magnify the target signal before tomographic readings are obtained with the extended version of the RA to improve the efficiency in terms of shots necessary to decipher information about the ground state eigenenergy or to detect readout errors on a qubit by qubit basis. If cost Hamiltonians that have discretely spaced eigenenergies are analyzed, these eigenenergy tomographic methods can be bypassed altogether.

The practical benefits of these approaches ultimately depend on the degree of initial overlap that can possibly be achieved, the post-selection cost, and the algorithmic cost accumulated by the controlled unitaries. Future work should expand upon this and build more efficient constructions of the controlled unitaries, effective methods at traversing to the true minimum, as well as other strategies for reducing resource costs. This work established the hybrid approach as promising for potentially preparing high quality solutions to combinatorial optimization problems on real quantum hardware, but further exploration needs to be made with respect to scalability and quantum resource advantage.

\begin{acknowledgments}
This material is based upon work supported by the National Science Foundation under Award No. 2417062. Christopher Ian Timms conceived the project, developed the methods, wrote the code, performed the simulations, analyzed the results, and wrote the manuscript.
\end{acknowledgments}

\bibliographystyle{quantum}
\bibliography{main}

@Article{Gaidai2024,
  author    = {Gaidai, Igor and Herrman, Rebekah},
  title     = {Performance analysis of multi-angle QAOA for p> 1},
  issn      = {2045-2322},
  number    = {1},
  pages     = {18911},
  volume    = {14},
  journal   = {Scientific Reports},
  publisher = {Nature Publishing Group UK London},
  year      = {2024},
  nolink    = {}
}

@Article{Herrman2022,
  author       = {Herrman, Rebekah and Lotshaw, Phillip C. and Ostrowski, James and Humble, Travis S. and Siopsis, George},
  date         = {2022},
  journaltitle = {Scientific Reports},
  title        = {Multi-angle quantum approximate optimization algorithm},
  issn         = {2045-2322},
  number       = {1},
  pages        = {6781},
  volume       = {12},
  publisher    = {Nature Publishing Group UK London},
  nolink    = {}
}

@Article{Choi2021,
  author       = {Choi, Kenneth and Lee, Dean and Bonitati, Joey and Qian, Zhengrong and Watkins, Jacob},
  date         = {2021},
  journaltitle = {Physical Review Letters},
  title        = {Rodeo algorithm for quantum computing},
  issn         = {0031-9007},
  number       = {4},
  pages        = {040505},
  volume       = {127},
  publisher    = {APS},
  nolink    = {}
}

@Article{Tate2023,
  author       = {Tate, Reuben and Moondra, Jai and Gard, Bryan and Mohler, Greg and Gupta, Swati},
  date         = {2023},
  journaltitle = {Quantum},
  title        = {Warm-started QAOA with custom mixers provably converges and computationally beats Goemans-Williamson's Max-Cut at low circuit depths},
  pages        = {1121},
  volume       = {7},
  publisher    = {Verein zur Förderung des Open Access Publizierens in den Quantenwissenschaften},
  nolink    = {}
}

@Article{Kivlichan2020,
  author       = {Kivlichan, Ian D. and Gidney, Craig and Berry, Dominic W. and Wiebe, Nathan and McClean, Jarrod and Sun, Wei and Jiang, Zhang and Rubin, Nicholas and Fowler, Austin and Aspuru-Guzik, Alán},
  date         = {2020},
  journaltitle = {Quantum},
  title        = {Improved fault-tolerant quantum simulation of condensed-phase correlated electrons via trotterization},
  pages        = {296},
  volume       = {4},
  publisher    = {Verein zur Förderung des Open Access Publizierens in den Quantenwissenschaften},
  nolink    = {}
}

@Article{Gu2026,
  author       = {Gu, Chenyi and Heinz, Matthias and Kiss, Oriel and Papenbrock, Thomas},
  date         = {2026},
  journaltitle = {Physical Review C},
  title        = {Toward scalable quantum computations of atomic nuclei},
  issn         = {2469-9985},
  number       = {3},
  pages        = {034321},
  volume       = {113},
  publisher    = {APS},
  nolink    = {}
}

@Article{Abrams1999,
  author       = {Abrams, Daniel S. and Lloyd, Seth},
  date         = {1999},
  journaltitle = {Physical Review Letters},
  title        = {Quantum algorithm providing exponential speed increase for finding eigenvalues and eigenvectors},
  number       = {24},
  pages        = {5162},
  volume       = {83},
  publisher    = {APS},
  nolink    = {}
}

@Article{Georgescu2014,
  author       = {Georgescu, Iulia M. and Ashhab, Sahel and Nori, Franco},
  date         = {2014},
  journaltitle = {Reviews of Modern Physics},
  title        = {Quantum simulation},
  issn         = {0034-6861},
  number       = {1},
  pages        = {153--185},
  volume       = {86},
  publisher    = {APS},
  nolink    = {}
}

@Article{Parker2020,
  author       = {Parker, Jeffrey B. and Joseph, Ilon},
  date         = {2020},
  journaltitle = {Physical Review A},
  title        = {Quantum phase estimation for a class of generalized eigenvalue problems},
  issn         = {2469-9926},
  number       = {2},
  pages        = {022422},
  volume       = {102},
  publisher    = {APS},
  nolink    = {}
}

@Book{Nielsen2000,
  author    = {Nielsen, Michael A. and Chuang, Isaac L.},
  date      = {2000},
  title     = {Quantum computation and quantum information},
  publisher = {Cambridge university press Cambridge},
  volume    = {1},
  nolink    = {}
}

@Article{Caves2003,
  author       = {Caves, Carlton M. and Deutsch, Ivan and Blume-Kohout, Robin},
  date         = {2003},
  title        = {Physical-resource demands for scalable quantum computation},
  pages        = {425--433},
  publisher    = {SPIE},
  volume       = {5111},
  journaltitle = {Fluctuations and Noise in Photonics and Quantum Optics},
  nolink    = {}
}

@Article{Cheng2024,
  author       = {Cheng, Lixue and Chen, Yu-Qin and Zhang, Shi-Xin and Zhang, Shengyu},
  date         = {2024},
  journaltitle = {Communications Physics},
  title        = {Quantum approximate optimization via learning-based adaptive optimization},
  issn         = {2399-3650},
  number       = {1},
  pages        = {83},
  volume       = {7},
  publisher    = {Nature Publishing Group UK London},
  nolink    = {}
}

@Article{Hadfield2023,
  author       = {Hadfield, Stuart and Hogg, Tad and Rieffel, Eleanor G.},
  date         = {2023},
  journaltitle = {Quantum Science and Technology},
  title        = {Analytical framework for quantum alternating operator ansätze},
  issn         = {2058-9565},
  number       = {1},
  pages        = {015017},
  volume       = {8},
  publisher    = {IOP Publishing},
  nolink    = {}
}

@Article{Guerreschi2019,
  author       = {Guerreschi, Gian Giacomo and Matsuura, Anne Y.},
  date         = {2019},
  journaltitle = {Scientific reports},
  title        = {QAOA for Max-Cut requires hundreds of qubits for quantum speed-up},
  issn         = {2045-2322},
  number       = {1},
  pages        = {6903},
  volume       = {9},
  publisher    = {Nature Publishing Group UK London},
  nolink    = {}
}

@Article{Huot2024,
  author       = {Huot, Chansreynich and Kea, Kimleang and Kim, Tae-Kyung and Han, Youngsun},
  date         = {2024},
  journaltitle = {IEEE Access},
  title        = {Enhancing knapsack-based financial portfolio optimization using quantum approximate optimization algorithm},
  issn         = {2169-3536},
  pages        = {183779--183791},
  volume       = {12},
  publisher    = {IEEE},
  nolink    = {}
}

@Article{Farhi2014,
  author       = {Farhi, Edward and Goldstone, Jeffrey and Gutmann, Sam},
  date         = {2014},
  journaltitle = {arXiv preprint arXiv:1411.4028},
  title        = {A quantum approximate optimization algorithm},
  nolink    = {}
}

@Article{Stechly2023,
  author       = {Stęchły, Michał and Gao, Lanruo and Yogendran, Boniface and Fontana, Enrico and Rudolph, Manuel},
  date         = {2023},
  journaltitle = {arXiv preprint arXiv:2305.13594},
  title        = {Connecting the Hamiltonian structure to the QAOA energy and Fourier landscape structure},
  nolink    = {}
}

@Article{Kremenetski2023,
  author       = {Kremenetski, Vladimir and Apte, Anuj and Hogg, Tad and Hadfield, Stuart and Tubman, Norm M.},
  date         = {2023},
  journaltitle = {arXiv preprint arXiv:2305.04455},
  title        = {Quantum alternating operator ansatz (QAOA) beyond low depth with gradually changing unitaries},
  nolink    = {}
}

@Article{Qian2024,
  author       = {Qian, Zhengrong and Watkins, Jacob and Given, Gabriel and Bonitati, Joey and Choi, Kenneth and Lee, Dean},
  date         = {2024},
  journaltitle = {The European Physical Journal A},
  title        = {Demonstration of the rodeo algorithm on a quantum computer},
  issn         = {1434-601X},
  number       = {7},
  pages        = {151},
  volume       = {60},
  publisher    = {Springer},
  nolink    = {}
}

@Article{Rocha2024,
  author       = {Rocha, Julio Cesar Siqueira and Gomes, Raphael Fortes Infante and Nogueira, Wallon Anderson Tadaiesky and Dias, Rodrigo Alves},
  date         = {2024},
  journaltitle = {Quantum Information Processing},
  title        = {Estimating the number of states of a quantum system via the rodeo algorithm for quantum computation: JCS Rocha et al.},
  issn         = {1573-1332},
  number       = {10},
  pages        = {345},
  volume       = {23},
  publisher    = {Springer},
  nolink    = {}
}

@Article{Cohen2023,
  author       = {Cohen, Thomas D. and Oh, Hyunwoo},
  date         = {2023},
  journaltitle = {Physical Review A},
  title        = {Optimizing the rodeo projection algorithm},
  issn         = {2469-9926},
  number       = {3},
  pages        = {032422},
  volume       = {108},
  publisher    = {APS},
  nolink    = {}
}

@Article{Patkowski2026,
  author       = {Patkowski, Matthew and Ayyildiz, Onat and Hunt, Katherine and Jansen, Nathan and Lee, Dean},
  date         = {2026},
  journaltitle = {arXiv preprint arXiv:2602.05978},
  title        = {Improved rodeo algorithm performance for spectral functions and state preparation},
  nolink    = {}
}

@Article{Blekos2024,
  author       = {Blekos, Kostas and Brand, Dean and Ceschini, Andrea and Chou, Chiao-Hui and Li, Rui-Hao and Pandya, Komal and Summer, Alessandro},
  date         = {2024},
  journaltitle = {Physics Reports},
  title        = {A review on quantum approximate optimization algorithm and its variants},
  issn         = {0370-1573},
  pages        = {1--66},
  volume       = {1068},
  publisher    = {Elsevier},
  nolink    = {}
}

@Article{Wurtz2022,
  author       = {Wurtz, Jonathan and Love, Peter J.},
  date         = {2022},
  journaltitle = {Quantum},
  title        = {Counterdiabaticity and the quantum approximate optimization algorithm},
  pages        = {635},
  volume       = {6},
  publisher    = {Verein zur Förderung des Open Access Publizierens in den Quantenwissenschaften},
  nolink    = {}
}

@Article{Yanakiev2024,
  author       = {Yanakiev, Nikola and Mertig, Normann and Long, Christopher K. and Arvidsson-Shukur, David R. M.},
  date         = {2024},
  journaltitle = {Physical Review A},
  title        = {Dynamic adaptive quantum approximate optimization algorithm for shallow, noise-resilient circuits},
  issn         = {2469-9926},
  number       = {3},
  pages        = {032420},
  volume       = {109},
  publisher    = {APS},
  nolink    = {}
}

@Article{Rocha2026,
  author       = {Rocha, Julio Cesar Siqueira and Dias, Rodrigo Alves},
  date         = {2026},
  journaltitle = {arXiv preprint arXiv:2603.16049},
  title        = {Qudit Implementation of the Rodeo Algorithm for Quantum Spectral Filtering},
  nolink    = {}
}

@Article{Bazavov2025,
  author       = {Bazavov, Alexei and Henke, Brandon and Hostetler, Leon and Lee, Dean and Lin, Huey-Wen and Pederiva, Giovanni and Shindler, Andrea},
  date         = {2025},
  journaltitle = {Physical Review D},
  title        = {Efficient state preparation for the Schwinger model with a theta term},
  issn         = {2470-0010},
  number       = {7},
  pages        = {074515},
  volume       = {111},
  publisher    = {APS},
  nolink    = {}
}

@Article{Hadfield2019,
  author       = {Hadfield, Stuart and Wang, Zhihui and O’gorman, Bryan and Rieffel, Eleanor G. and Venturelli, Davide and Biswas, Rupak},
  date         = {2019},
  journaltitle = {Algorithms},
  title        = {From the quantum approximate optimization algorithm to a quantum alternating operator ansatz},
  issn         = {1999-4893},
  number       = {2},
  pages        = {34},
  volume       = {12},
  publisher    = {MDPI},
  nolink    = {}
}

@Article{Wang2024,
  author       = {Wang, Peiyan and Du, Weijie and Zuo, Wei and Vary, James P.},
  date         = {2024},
  journaltitle = {Physical Review C},
  title        = {Nuclear scattering via quantum computing},
  issn         = {2469-9985},
  number       = {6},
  pages        = {064623},
  volume       = {109},
  publisher    = {APS},
  nolink    = {}
}

@Article{FortesInfanteGomes2024,
  author       = {Fortes Infante Gomes, Raphael and Siqueira Rocha, Julio Cesar and Anderson Tadaiesky Nogueira, Wallon and Alves Dias, Rodrigo},
  date         = {2024},
  journaltitle = {arXiv e-prints},
  title        = {Unraveling Rodeo Algorithm Through the Zeeman Model},
  pages        = {arXiv--2407},
  nolink    = {}
}

@Article{Chen2024,
  author       = {Chen, Kuan-Cheng and Xu, Xiaotian and Burt, Felix and Liu, Chen-Yu and Yu, Shang and Leung, Kin K.},
  date         = {2024},
  title        = {Noise-aware distributed quantum approximate optimization algorithm on near-term quantum hardware},
  pages        = {144--149},
  publisher    = {IEEE},
  volume       = {2},
  issn         = {9798331541378},
  journaltitle = {2024 IEEE International Conference on Quantum Computing and Engineering (QCE)},
  nolink    = {}
}

@Article{Farhi2016,
  author       = {Farhi, Edward and Harrow, Aram W.},
  date         = {2016},
  journaltitle = {arXiv preprint arXiv:1602.07674},
  title        = {Quantum supremacy through the quantum approximate optimization algorithm},
  nolink    = {}
}

@Article{Medvidovic2021,
  author       = {Medvidovic, Matija and Carleo, Giuseppe},
  date         = {2021},
  journaltitle = {npj Quantum Information},
  title        = {Classical variational simulation of the quantum approximate optimization algorithm},
  issn         = {2056-6387},
  number       = {1},
  pages        = {101},
  volume       = {7},
  publisher    = {Nature Publishing Group UK London},
  nolink    = {}
}

@Article{Lotshaw2022,
  author       = {Lotshaw, Phillip C. and Nguyen, Thien and Santana, Anthony and McCaskey, Alexander and Herrman, Rebekah and Ostrowski, James and Siopsis, George and Humble, Travis S.},
  date         = {2022},
  journaltitle = {Scientific Reports},
  title        = {Scaling quantum approximate optimization on near-term hardware},
  issn         = {2045-2322},
  number       = {1},
  pages        = {12388},
  volume       = {12},
  publisher    = {Nature Publishing Group UK London},
  nolink    = {}
}

@Article{Rajabi2026,
  author       = {Rajabi, Ali and Hasanzadeh, Milad and Kargarian, Amin},
  date         = {2026},
  journaltitle = {arXiv preprint arXiv:2606.26297},
  title        = {A Distributed Quantum Approximate Optimization Algorithm Simulator for Engineering Design Optimization},
  nolink    = {}
}

@Article{LaRose2022,
  author       = {LaRose, Ryan and Rieffel, Eleanor and Venturelli, Davide},
  date         = {2022},
  journaltitle = {Quantum Machine Intelligence},
  title        = {Mixer-phaser ansätze for quantum optimization with hard constraints},
  issn         = {2524-4906},
  number       = {2},
  pages        = {17},
  volume       = {4},
  publisher    = {Springer},
  nolink    = {}
}

@Article{Goemans1995,
  author       = {Goemans, Michel X. and Williamson, David P.},
  date         = {1995},
  journaltitle = {Journal of the ACM (JACM)},
  title        = {Improved approximation algorithms for maximum cut and satisfiability problems using semidefinite programming},
  issn         = {0004-5411},
  number       = {6},
  pages        = {1115--1145},
  volume       = {42},
  publisher    = {ACM New York, NY, USA},
  nolink    = {}
}

@Article{Karp1972,
  author       = {Karp, Richard M.},
  date         = {1972},
  title        = {Reducibility among combinatorial problems},
  pages        = {85--103},
  publisher    = {Springer},
  journaltitle = {Complexity of Computer Computations: Proceedings of a symposium on the Complexity of Computer Computations, held March 20-22, 1972, at the IBM Thomas J. Watson Research Center, Yorktown Heights, New York, and sponsored by the Office of Naval Research, Mathematics Program, IBM World Trade Corporation, and the IBM Research Mathematical Sciences Department},
  nolink    = {}
}

@Book{Garey2002,
  author    = {Garey, Michael R. and Johnson, David S.},
  date      = {2002},
  title     = {Computers and intractability},
  publisher = {wh freeman New York},
  volume    = {29},
  nolink    = {}
}

@Article{Sureshbabu2024,
  author       = {Sureshbabu, Shree Hari and Herman, Dylan and Shaydulin, Ruslan and Basso, Joao and Chakrabarti, Shouvanik and Sun, Yue and Pistoia, Marco},
  date         = {2024},
  journaltitle = {Quantum},
  title        = {Parameter setting in quantum approximate optimization of weighted problems},
  pages        = {1231},
  volume       = {8},
  publisher    = {Verein zur Förderung des Open Access Publizierens in den Quantenwissenschaften},
  nolink    = {}
}

@Article{Magann2022,
  author       = {Magann, Alicia B. and Rudinger, Kenneth M. and Grace, Matthew D. and Sarovar, Mohan},
  date         = {2022},
  journaltitle = {Physical Review A},
  title        = {Lyapunov-control-inspired strategies for quantum combinatorial optimization},
  issn         = {2469-9926},
  number       = {6},
  pages        = {062414},
  volume       = {106},
  publisher    = {APS},
  nolink    = {}
}

@Book{Watrous2018,
  author    = {Watrous, John},
  date      = {2018},
  title     = {The theory of quantum information},
  publisher = {Cambridge university press Cambridge},
  volume    = {1},
  nolink    = {}
}

@Book{Wilde2013,
  author    = {Wilde, Mark},
  date      = {2013},
  title     = {Quantum information theory},
  publisher = {Cambridge university press Cambridge, UK},
  volume    = {2},
  nolink    = {}
}

@Article{Bravyi2022,
  author       = {Bravyi, Sergey and Kliesch, Alexander and Koenig, Robert and Tang, Eugene},
  date         = {2022},
  journaltitle = {Quantum},
  title        = {Hybrid quantum-classical algorithms for approximate graph coloring},
  pages        = {678},
  volume       = {6},
  publisher    = {Verein zur Förderung des Open Access Publizierens in den Quantenwissenschaften},
  nolink    = {}
}

@Article{Tate2025,
  author       = {Tate, Reuben and Eidenbenz, Stephan},
  date         = {2025},
  journaltitle = {Theoretical Computer Science},
  title        = {Theoretical approximation ratios for warm-started QAOA on 3-regular Max-Cut instances at depth p= 1},
  issn         = {0304-3975},
  pages        = {115571},
  publisher    = {Elsevier},
  nolink    = {}
}

@Article{Shaydulin2021,
  author       = {Shaydulin, Ruslan and Hadfield, Stuart and Hogg, Tad and Safro, Ilya},
  date         = {2021},
  journaltitle = {Quantum Information Processing},
  title        = {Classical symmetries and the quantum approximate optimization algorithm},
  issn         = {1570-0755},
  number       = {11},
  pages        = {359},
  volume       = {20},
  publisher    = {Springer},
  nolink    = {}
}

@Article{Dam2023,
  author       = {van Dam, Wim and Mykhailova, Mariia and Soeken, Mathias},
  date         = {2023},
  title        = {Using azure quantum resource estimator for assessing performance of fault tolerant quantum computation},
  pages        = {1414--1419},
  journaltitle = {Proceedings of the SC'23 Workshops of the International Conference on High Performance Computing, Network, Storage, and Analysis},
  nolink    = {}
}

@Article{Google2025,
  author       = {Acharya, Rajeev et al.},
  date         = {2025},
  journaltitle = {Nature},
  title        = {Quantum error correction below the surface code threshold},
  issn         = {0028-0836},
  number       = {8052},
  pages        = {920--926},
  volume       = {638},
  publisher    = {Nature Publishing Group UK London},
  nolink    = {}
}

@Book{Brent2011,
  author    = {Brent, Richard P. and Zimmermann, Paul},
  date      = {2011},
  title     = {Modern computer arithmetic},
  publisher = {Cambridge University Press Cambridge},
  volume    = {18},
  nolink    = {}
}

@Book{Jones2013,
  author    = {Jones, Nathan Cody},
  date      = {2013},
  title     = {Logic synthesis for fault-tolerant quantum computers},
  publisher = {Stanford University},
  issn      = {9798662532250},
  nolink    = {}
}

@Article{BenattiNoise,
  author    = {Benatti, Fabio and Floreanini, Roberto and Marzolino, Ugo},
  title     = {Sub-shot-noise quantum metrology with entangled identical particles},
  issn      = {0003-4916},
  number    = {4},
  pages     = {924--935},
  volume    = {325},
  journal   = {Annals of Physics},
  publisher = {Elsevier},
  year      = {2010},
  nolink    = {}
}

@Article{Omanakuttan2025,
  author       = {Omanakuttan, Sivaprasad and He, Zichang and Zhang, Zhiwei and Hao, Tianyi and Babakhani, Arman and Boulebnane, Sami and Chakrabarti, Shouvanik and Herman, Dylan and Sullivan, Joseph and Perlin, Michael A.},
  date         = {2025},
  journaltitle = {arXiv preprint arXiv:2504.01897},
  title        = {Threshold for fault-tolerant quantum advantage with the quantum approximate optimization algorithm},
  nolink    = {}
}

@Article{He2026,
  author       = {He, Zichang and Apte, Anuj and Augustino, Brandon and Babakhani, Arman and Khan, Abid and Omanakuttan, Sivaprasad and Shaydulin, Ruslan},
  date         = {2026},
  journaltitle = {arXiv preprint arXiv:2603.10191},
  title        = {Regularized Warm-Started Quantum Approximate Optimization and Conditions for Surpassing Classical Solvers on the Max-Cut Problem},
  nolink    = {}
}

@Article{Quiroz2025,
  author       = {Quiroz, Gregory and Titum, Paraj and Lotshaw, Phillip and Lougovski, Pavel and Schultz, Kevin and Dumitrescu, Eugene and Hen, Itay},
  date         = {2025},
  journaltitle = {Physical Review Research},
  title        = {Quantifying the impact of precision errors on quantum approximate optimization algorithms},
  issn         = {2643-1564},
  number       = {2},
  pages        = {023240},
  volume       = {7},
  publisher    = {APS},
  nolink    = {}
}

@Article{Vikstaal2020,
  author       = {Vikstål, Pontus and Grönkvist, Mattias and Svensson, Marika and Andersson, Martin and Johansson, Göran and Ferrini, Giulia},
  date         = {2020},
  journaltitle = {Physical Review Applied},
  title        = {Applying the quantum approximate optimization algorithm to the tail-assignment problem},
  issn         = {2331-7019},
  number       = {3},
  pages        = {034009},
  volume       = {14},
  publisher    = {APS},
  nolink    = {}
}

@Article{Heger2018,
  author       = {Heger, Marec W. and Koch, Christiane P. and Reich, Daniel M.},
  date         = {2018},
  journaltitle = {arXiv preprint arXiv:1807.06523},
  title        = {Optimized sampling of mixed-state observables},
  nolink    = {}
}

@Article{Tanaka2021,
  author    = {Tanaka, Tomoki and Suzuki, Yohichi and Uno, Shumpei and Raymond, Rudy and Onodera, Tamiya and Yamamoto, Naoki},
  title     = {Amplitude estimation via maximum likelihood on noisy quantum computer},
  issn      = {1570-0755},
  number    = {9},
  pages     = {293},
  volume    = {20},
  journal   = {Quantum Information Processing},
  publisher = {Springer},
  year      = {2021},
  nolink    = {}
}

@Article{Bravyi2021,
  author    = {Bravyi, Sergey and Sheldon, Sarah and Kandala, Abhinav and Mckay, David C. and Gambetta, Jay M.},
  title     = {Mitigating measurement errors in multiqubit experiments},
  issn      = {2469-9926},
  number    = {4},
  pages     = {042605},
  volume    = {103},
  journal   = {Physical Review A},
  publisher = {APS},
  year      = {2021},
  nolink    = {}
}

@Article{Polloreno2025,
  author       = {Polloreno, Anthony M. and Carignan-Dugas, Arnaud and Hines, Jordan and Blume-Kohout, Robin and Young, Kevin and Proctor, Timothy},
  date         = {2025},
  journaltitle = {Quantum},
  title        = {A theory of direct randomized benchmarking},
  pages        = {1848},
  volume       = {9},
  publisher    = {Verein zur Förderung des Open Access Publizierens in den Quantenwissenschaften},
  nolink    = {}
}

@Article{Peters2023,
  author       = {Peters, Evan and Li, Andy C. Y. and Perdue, Gabriel N.},
  date         = {2023},
  journaltitle = {Physical Review A},
  title        = {Perturbative readout-error mitigation for near-term quantum computers},
  issn         = {2469-9926},
  number       = {6},
  pages        = {062426},
  volume       = {107},
  publisher    = {APS},
  nolink    = {}
}

@Article{Xue2020,
  author       = {Xue, Xiao and D’anjou, Benjamin and Watson, Thomas F. and Ward, Daniel R. and Savage, Donald E. and Lagally, Max G. and Friesen, Mark and Coppersmith, Susan N. and Eriksson, Mark A. and Coish, William A.},
  date         = {2020},
  journaltitle = {Physical Review X},
  title        = {Repetitive quantum nondemolition measurement and soft decoding of a silicon spin qubit},
  issn         = {2160-3308},
  number       = {2},
  pages        = {021006},
  volume       = {10},
  publisher    = {APS},
  nolink    = {}
}

@Article{Maciejewski2021,
  author    = {Maciejewski, Filip B. and Baccari, Flavio and Zimborás, Zoltán and Oszmaniec, Michał},
  title     = {Modeling and mitigation of cross-talk effects in readout noise with applications to the quantum approximate optimization algorithm},
  pages     = {464},
  volume    = {5},
  journal   = {Quantum},
  publisher = {Verein zur Förderung des Open Access Publizierens in den Quantenwissenschaften},
  year      = {2021},
  nolink    = {}
}

\appendix

\section{How Initial Fidelity Scales with Problem Size}

\begin{figure}
\centering
	\includegraphics[width=0.9\columnwidth]{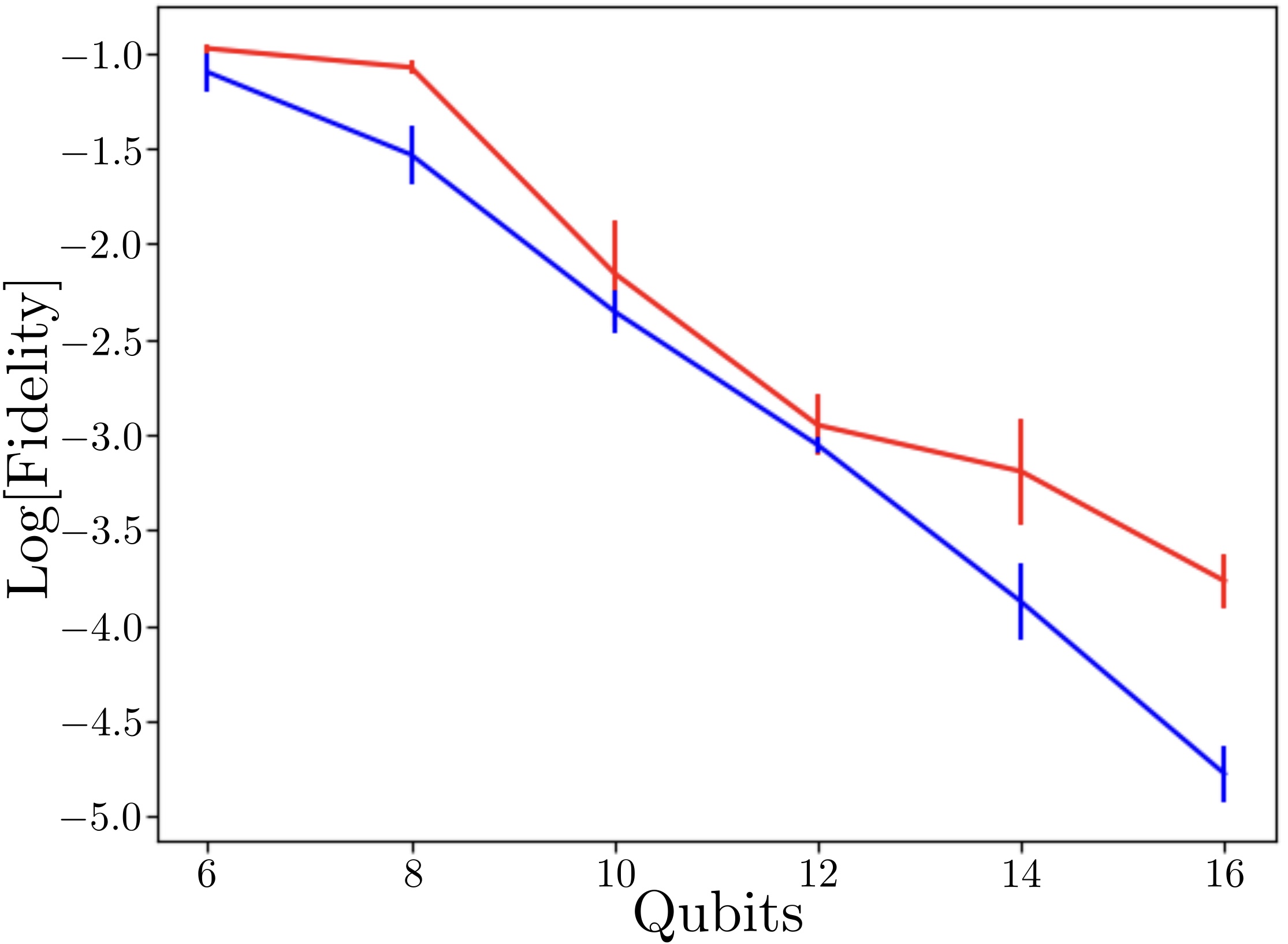}
    \caption{The log base 2 of the fidelity between the output state of a single layer of MA-QAOA and the ground state of the relevant cost Hamiltonian for both unweighted, 3-Regular graphs (red) and weighted, 3-Regular graphs (blue). Each problem size (defined by the number of qubits) involves 10 sample graphs for both types of graphs and each sample graph involves the L-BFGS-B method applied 10 times to find 10 different possible optimal solutions. The best of the 10 solutions found using the L-BFGS-B method for each of the sample graphs is used to construct both of the curves and the error bars are taken over the sample graphs.}
    \label{fig:MAQAOAFidelity}
\end{figure}

Figure~\ref{fig:MAQAOAFidelity} illustrates how the fidelity of the output wave function of a single layer of MA-QAOA with the ground state solution scales with the number of qubits for weighted, 3-Regular graphs (blue) and unweighted, 3-Regular graphs (red). The error bars are taken over 10 sample graphs. The scheme used to obtain these fidelities are to have the L-BFGS-B method find optimal solutions 10 times for each sample graph and use the solution with the highest fidelity with the ground state as the ultimate solution for that sample graph. The benefit of using this local optimization strategy as opposed to one that uses a global optimizer is that the global optimizer may consistently find global minima that make use of low lying excited states as opposed to the ground state, since MA-QAOA optimizes the approximation ratio; whereas a local optimizer might get trapped in sub-optimal minima that do actually have a high degree of overlap with the ground state. 

Both curves in Figure~\ref{fig:MAQAOAFidelity} show that the fidelity decays by significantly less than a factor of four every time the problem size increases by two qubits. With the exception of transitions involving both qubits being greater than or equal to 12, the weighted graphs (blue) have a fidelity that decays by a factor of noticeably less than two and decays by a factor of around two otherwise. Meanwhile, the unweighted graphs consistently maintain a decay of less than a factor of two and the transitions involving both qubits being greater than or equal to 12 even appear to exemplify behavior of a considerably decelerated decay. A lower decay is beneficial for a RA enhancement because it indicates that fewer iterations of the RA are needed to enhance the solution state even as the problem size increases, and if similar behavior can be achieved for the weighted graphs at larger problem sizes, then it would indicate that fewer qubits would be required in the third register to resolve the appropriate eigenenergy. Multiple layers may also slow this rate of decay.

\end{document}